\documentclass[aps,11pt]{revtex4}
\usepackage{times}
\usepackage{amssymb}
\usepackage{amsmath}
\usepackage{graphicx}
\usepackage{epsfig}
\usepackage{dcolumn}
\usepackage{color}
\usepackage{bm}
\usepackage{hyperref}

\begin{document}
\title{Quantum geometry of nonreciprocal magnetotransport in static and oscillating magnetic fields}

\author{Anwei Zhang}
\email{zhanganwei@shnu.edu.cn}
\affiliation{Department of Physics, Mathematics $\&$ Science College, Shanghai Normal University, No. 100 Guilin Road, Shanghai, 200234 China}

\begin{abstract}
%Nonreciprocal magnetotransport in chiral and noncentrosymmetric conductors
%arises from a mixture of extrinsic scattering, Lorentz deflection, and
%orbital and quantum-geometric contributions, and separating these channels
%remains difficult. Most prior analyses combine a uniform oscillating
%electric field with an independently applied static magnetic field, so the
%response to a single transverse electromagnetic mode and the role of the
%low-frequency limit have been explored less systematically. 
We derive
the orbital contribution to the nonreciprocal magnetotransport from a finite
wave vector Matsubara Green's function
and treat two field configurations: a transverse electromagnetic mode
that drives third-harmonic generation, and an alternating electric field
combined with a static magnetic field. Expanding the low-frequency response in powers of $\tau$, the inverse adiabatic switch-on rate in a clean system, we identify four contributions scaling as
$\tau^{3}$, $\tau^{2}$, $\tau^{1}$, and $\tau^{0}$, expressed in terms of
quantum geometric quantities including the Berry curvature, the
energy-normalized quantum metric, and the skewness tensor. A semiclassical treatment reproduces the Green's function results under the same collisionless adiabatic switch-on prescription, whereas taking the steady state dc limit at a finite transport lifetime $\tau_{tr}$ reweights the relative geometric contributions, 
even in the intrinsic conductivity,  which in this limit is purely Hall. We show that the intrinsic conductivity governed by the skewness tensor can be measured in a two-dimensional array of chains subject to a static magnetic field perpendicular to the plane.
 Our analysis clarifies how the
field configuration and the relaxation prescription determine which quantum
geometric quantity enters the nonreciprocal magnetotransport.
\end{abstract}

\maketitle

\section{Introduction}
Electrical conduction is nonreciprocal when the same current, passed in opposite directions through a conductor, produces voltage drops of different magnitudes. A classic example is electrical magnetochiral anisotropy~\cite{Rikken2001,pop2014electrical,morimoto2016chiral}. In a chiral conductor, the longitudinal resistance  acquires an \(\mathbf{I}\cdot\mathbf{B}\) correction whose  coefficient changes sign between the two enantiomers. More broadly, the  field can induce both longitudinal and transverse nonlinear responses, including unidirectional magnetoresistance,  the nonlinear planar Hall effect, and nonreciprocal electrical transport~\cite{tokura2018nonreciprocal,nagaosa2024nonreciprocal,li2026nonreciprocal,suarez2025nonlinear}. We refer to these responses collectively as nonreciprocal magnetotransport.
%At this order,  the bulk current density contains a term that is propriate to $\mathbf E^2 \mathbf B$. Its symmetry can be read off from the fact that  the current and electric field are   polar vector and magnetic field is axial, thus it survives only when inversion symmetry is broken.
Experimentally, the second-harmonic signal that is odd in \(\mathbf B\) allows
the response to be isolated by reversing the magnetic field. 
 Such measurements in trigonal tellurium resolve the directional dependence of transport within the chiral lattice~\cite{Rikken2019,Suarez2025}. In charge-ordered \(\mathrm{CsV_3Sb_5}\),  field controlled switching of the signal provides an electrical probe that reads out the handedness of the electronic ordered state~\cite{Guo2022}.

There are distinct microscopic mechanisms for the response.
The magnetic field induced shift of the band energies and the deflection of the carriers account for second-harmonic generation in Weyl metals and for several contributions to nonlinear magnetoresistivity in two dimensions~\cite{morimoto2016semiclassical,PhysRevB.105.045421}. For \(\mathrm{ZrTe_5}\), a Landau-level calculation traced the longitudinal second-order conductivity to the breaking of a specific mirror symmetry~\cite{PhysRevB.109.085202}. First-principles work on tellurium attributes the intrinsic magnetochiral response mainly to the orbital magnetic
moment~\cite{liu2025intrinsic}, although the scaling observed in experiment points instead to extrinsic scattering~\cite{Suarez2025}.
The distinction persists even in high-mobility systems, where Lorentz deflection and skew scattering coexist~\cite{Xiao2026}. 
Quantum geometry also contributes to this response. The field induced displacement of a wave packet modifies its Berry connection and curvature~\cite{PhysRevLett.112.166601}, and the resulting change in the Berry connection polarizability produces an intrinsic nonlinear planar Hall current~\cite{PhysRevLett.130.126303}. Orbital contributions of this current have been analyzed for chiral nodal fermions and for  \(\mathrm{CuTlSe_2}\)~\cite{PhysRevB.111.075145,qdvf-q7w9}, and the
associated planar Hall response is found to persist up to room temperature in  \(\mathrm{TaIrTe_4}\)~\cite{Jiang2026}. Geometry also governs longitudinal transport. In models of the chiral loop-current order of kagome
metals, the momentum dependence of the quantum metric can boost the magnetochiral anisotropy~\cite{Tazai2025}.  %Distinguishing the geometric terms that dissipate power from those that generate a Hall current requires isolating, at fixed magnetic field, the component  fully symmetric under exchange of the current and electric field indices~\cite{SciPostPhysCore.5.3.039}.

Previous studies have mainly considered the case in which  two uniform electric fields oscillating at \(\omega_0\), combined  with an independently applied static magnetic field,  drive a current at \(2\omega_0\). If instead the electric and magnetic fields belong to a single transverse electromagnetic mode, Faraday's law  locks their relative orientation, and the  current oscillates at \(3\omega_0\). The two configurations therefore probe different frequency arguments of the cubic response, \((\omega_0,\omega_0,0)\) and \((\omega_0,\omega_0,\omega_0)\). In the latter case, the orbital contribution lies in the part of the response linear in the input wave vector, which finite wave vector formulations of the nonlinear response make accessible~\cite{Gassner2023,McKay2024,zhang2025quantum}. The low-frequency limit demands caution even in the static magnetic field configuration: switching each input on
adiabatically in a clean system, as opposed to relaxing carrier occupations at a fixed transport rate, yields distinct
intraband denominators at the second harmonic~\cite{PhysRevB.97.235446}. It is therefore natural to ask how nonreciprocal magnetotransport behaves when the field configuration, or the order in which the low-frequency limit is taken, is altered.

In this work, we investigate the orbital contribution to nonreciprocal
magnetotransport in both configurations from a finite wave vector Matsubara Green's function, in which  the interaction and the current vertices retain their wave vector dependence. For two nondegenerate bands, we resolve the low-frequency response into contributions of order \(\tau^{3}\), \(\tau^{2}\), \(\tau^1\), and \(\tau^{0}\). The resulting expressions are expressed through the Berry curvature, the energy-normalized quantum metric,  the skewness tensor weighted by the inverse square of the interband energy gap, together with related quantum geometric quantities of the Bloch states. For the static magnetic field configuration,  in addition to the Green's function approach, we use a semiclassical wave packet and Boltzmann approach to obtain contributions at all four orders,  each of which is also expressed in terms of  quantum geometric quantities. The semiclassical calculation reproduces the  Green's function result under the same collisionless switching prescription, whereas taking instead the steady dc limit at a finite transport lifetime \(\tau_{tr}\) changes the relative weights of the geometric terms in the response, even in the intrinsic contribution of the conductivity. We show that
the \(\tau_{\mathrm{tr}}^{3}\) and \(\tau_{\mathrm{tr}}^{2}\) terms agree with previous results. The \(\tau_{\mathrm{tr}}^{1}\) term yields the previously unrecognized contributions from the normalized quantum metric and magnetic field induced shift. We obtain the intrinsic contribution within the two-band model and show that under the steady state prescription it reduces to a purely Hall response, with the occupations relaxing toward the field-corrected Fermi distribution.
%how its intrinsic Ohmic and Hall components depend on the dc prescription.
 %We  find that, for the tilted Dirac model, the peak magnitudes of both the longitudinal and the transverse intrinsic components are larger in the collisionless adiabatic limit than in the constant-relaxation-time approximation. 
% We also show that, for the tilted Dirac model in a static magnetic field perpendicular to the
%plane, rotating the in-plane electric field reverses the sign of the intrinsic current measured along a
%fixed axis in the steady dc limit, while this current keeps its sign in the collisionless limit. 
 %The intrinsic contribution in the steady dc limit can pass through zero as the in-plane electric field is rotated, whereas in the collisionless limit this zero disappears and the current keeps its sign.
We further show that a two-dimensional array of chains in a static magnetic field normal to the plane provides a platform on which the intrinsic conductivity governed by the skewness tensor can be measured.

\section{Formalism of third-order electromagnetic response}
We consider a periodic crystalline system described by the Hamiltonian $H_0$. In the presence of an external electromagnetic field,  the minimal substitution  $\mathbf{p}\rightarrow \mathbf{p}+e \mathbf{A}$ yields the total Hamiltonian $H=H_0+H^{'}$, where $\mathbf{p}$ is the canonical momentum of the system, $-e$ is the electron charge, and $\mathbf{A}$ is the vector potential. The interaction Hamiltonian $H^{'}$ is obtained by expanding the total Hamiltonian in powers of the vector potential as
$H^{'}=H^{(1)}+H^{(2)}+H^{(3)}+O(\mathbf{A}^4)$, where
\begin{eqnarray}\label{e1}
   H^{(1)}&=&\frac e2\{A_\nu,\hat{v}_\nu\}, \nonumber\\H^{(2)}&=&\frac{e^2}{8} \{A_\nu,\{A_\gamma,\hat{h}_{\nu\gamma}\}\}, \nonumber\\H^{(3)} &=&\frac{e^3}{48} \{A_\nu,\{A_\gamma,\{A_\delta,\hat{h}_{\nu\gamma\delta}\}\}\}.
\end{eqnarray}
 Here, $\{A,B\}$ denotes the anticommutator $AB+BA$, $\hat{h}_{\nu\dots\delta}\equiv\partial_{p_{\nu}}\dots\partial_{p_{\delta}} H_0$, and $\hat{v}_{\nu}=\partial_{p_{\nu}}H_0$ is the velocity operator in the absence of the external field.
All interaction terms have been symmetrized, we set $\hbar=1$, and summation over repeated indices is implied.

The current density operator in momentum space  takes the form~\cite{Dressel_Grüner_2002}
\begin{equation}\label{e2}
\hat{j}_{\mu}(\mathbf{q},t)=-\frac{e}{2V}\{\partial_{p_{\mu}}H,e^{-i\mathbf{q}\cdot\mathbf{r}}\}.
\end{equation}
 Substituting the  Hamiltonian in Eq.~(\ref{e1}) into Eq.~(\ref{e2}) and expanding in powers of the vector potential, we obtain $\hat{j}_{\mu}(\mathbf{q},t)=\hat{j}_{\mu}^{(0)}(\mathbf{q})+\hat{j}_{\mu}^{(1)}(\mathbf{q},t)+\hat{j}_{\mu}^{(2)}(\mathbf{q},t)+\hat{j}_{\mu}^{(3)}(\mathbf{q},t)+O(\mathbf{A}^4)$, with
\begin{eqnarray}\label{e3}
   \hat{j}_{\mu}^{(0)}(\mathbf{q})&=&-\frac e{2V}\{\hat{v}_\mu,e^{-i\mathbf{q}\cdot\mathbf{r}}\},\nonumber\\
   \hat{j}_{\mu}^{(1)}(\mathbf{q},t)&=&-\frac{e^2}{4V}
\{\{A_\nu,\hat{h}_{\mu\nu}\},e^{-i\mathbf{q}\cdot\mathbf{r}}\}, \nonumber\\
\hat{j}_{\mu}^{(2)}(\mathbf{q},t) &=&-\frac{e^3}{16V}
\{\{A_\nu,\{A_\gamma,\hat{h}_{\mu\nu\gamma}\}\},
e^{-i\mathbf{q}\cdot\mathbf{r}}\}, \nonumber\\
\hat{j}_{\mu}^{(3)} (\mathbf{q},t)&=&-\frac{e^4}{96V}
\{
\{A_\nu,\{A_\gamma,\{A_\delta,\hat{h}_{\mu\nu\gamma\delta}\}\}\},
e^{-i\mathbf{q}\cdot\mathbf{r}}
\}.
\end{eqnarray}
Here, $\mathbf{q}$ is the output wave vector of the current,
$V$ is the volume of the system, and the time dependence comes from the external field.

Using the second quantization method, the expectation value of the current  operator can be written as
\begin{equation}\label{n01}
\langle\hat{j}_{\mu}(\mathbf{q},\tau_t)\rangle
=\sum_{n,m,\mathbf{k}',\mathbf{k}}
\langle\psi_n(\mathbf{k}')|\hat{j}_{\mu}(\mathbf{q},\tau_t )|\psi_m(\mathbf{k})\rangle
\langle\hat{a}^{\dagger}_{n}(\mathbf{k}',\tau_t)\hat{a}_{m}(\mathbf{k},\tau_t)\rangle,
\end{equation}
where $|\psi_m(\mathbf{k})\rangle=e^{i\mathbf{k}\cdot \mathbf{r}}|u_m(\mathbf{k})\rangle$ is the Bloch eigenstate of $H_0$, labeled by band index $m$ and Bloch wave vector $\mathbf{k}$, with  $|u_m(\mathbf{k})\rangle$  the periodic part of the Bloch wavefunction,
$\hat{a}^{\dagger}_{n}(\mathbf{k}',\tau_t)$
and $\hat{a}_{m}(\mathbf{k},\tau_t)$ are the fermionic creation and annihilation
operators, respectively, and $\tau_t$ denotes the imaginary time.  At finite temperature, the average is taken over the
grand canonical ensemble,
$\langle\cdots\rangle=Z^{-1}\mathrm{Tr}[e^{-\beta\widetilde{H}}\cdots]$, where
$Z=\mathrm{Tr}[e^{-\beta\widetilde{H}}]$ is the grand canonical partition
function, $\beta=1/(k_{B}T)$ the inverse temperature,
$\widetilde{H}=H-\mu\hat{N}$, $\mu$ the chemical potential, $\hat{N}$ the
particle number operator, and $\mathrm{Tr}$ the trace. The bra $\langle\psi_n(\mathbf{k}')|$, the operator
$\hat{j}_{\mu}(\mathbf{q},\tau_t)$, and the ket $|\psi_m(\mathbf{k})\rangle$
contribute the phase factors $e^{-i\mathbf{k}'\cdot\mathbf{r}}$,
$e^{-i(\mathbf{q}-\mathbf{Q}_l)\cdot\mathbf{r}}$, and $e^{i\mathbf{k}\cdot\mathbf{r}}$,
respectively, and the average value of the current is invariant under the
replacement $\mathbf{r}\to\mathbf{r}+\mathbf{R}$ with an arbitrary lattice vector
$\mathbf{R}$. This requires  $\mathbf{k}'=\mathbf{k}-\mathbf{q}+\mathbf{Q}_l$. Equation~(\ref{n01})
then reduces to
\begin{equation}\label{001}
\langle\hat{j}_{\mu}(\mathbf{q},\tau_t)\rangle
=\sum_{\mathbf{k},l}\mathrm{Tr}\big[\hat{j}_{\mu}(\mathbf{q},\tau_t)\mathcal{G}(\mathbf{k},\tau_t;\mathbf{k}-\mathbf{q}+\mathbf{Q}_l,\tau_t^{+})\big],
\end{equation}
where $\mathbf{Q}_l$  is the wave vector carried by the  vector
potentials in the current operator, $\tau_t^{+}=\tau_t+0^{+}$, and 
$\mathcal{G}(\mathbf{k},\tau_t;\mathbf{k}-\mathbf{q}+\mathbf{Q}_l,\tau_t^{+})$
is the exact Green's function in the presence of the external electromagnetic field, whose matrix elements are $\mathcal{G}_{mn}(\mathbf{k},\tau_t;\mathbf{k}-\mathbf{q}+\mathbf{Q}_l,\tau_t^{+})=-\langle T\hat{a}_{m}(\mathbf{k},\tau_t)\hat{a}^{\dagger}_{n}(\mathbf{k}-\mathbf{q}+\mathbf{Q}_l,\tau_t^+)\rangle$.
Fourier transforming the current operator and the exact Green's function: 
$\langle\hat{j}_\mu(\mathbf{q},i\omega)\rangle=\int_0^\beta d\tau_t e^{i\omega\tau_t}\langle\hat{j}_\mu(\mathbf{q},\tau_t)\rangle$, $\hat{j}_\mu(\mathbf{q},\tau_t)=\beta^{-1}\sum_{i\Omega_l}e^{-i\Omega_l\tau_t}\hat{j}_\mu(\mathbf{q},i\Omega_l)$, and $\mathcal{G}(\mathbf{k},\tau_t;\mathbf{k}-\mathbf{q}+\mathbf{Q}_l,\tau_t^{+})=\beta^{-1}\sum_{i\omega_n,i\omega_{n'}}e^{-i\omega_n\tau_t+i\omega_{n'}\tau_t^{+}}\mathcal{G}(\mathbf{k},i\omega_n;\mathbf{k}-\mathbf{q}+\mathbf{Q}_l,i\omega_{n'})$,
and substituting them into Eq.~(\ref{001}), one obtains
\begin{eqnarray}\label{04}
\langle \hat{j}_{\mu}(\mathbf{q},i\omega) \rangle=\frac{1}{\beta}\sum_{\mathbf{k},i\omega_n,l}\mathrm{Tr}\big[\hat{j}_{\mu}(\mathbf{q},i\Omega_l) \mathcal {G}(\mathbf{k},i\omega_n;\mathbf{k}-\mathbf{q}+\mathbf{Q}_l,i\omega_n-i\omega+i\Omega_l)\big].
\end{eqnarray}
Here, $\omega$ and $\Omega_l$ are the bosonic Matsubara frequencies, which after
analytic continuation correspond respectively to the output frequency of the current and 
the frequency carried by the input vector potentials in the current operator, 
while $\omega_n$ and $\omega_{n'}$ denote the
fermionic Matsubara frequencies.
We consider the third-harmonic generation driven by a monochromatic input field $\mathbf{A}=\mathbf{A}(\mathbf{q}_{0},\omega_{0})e^{i(\mathbf{q}_{0}\cdot\mathbf{r}-\omega_{0}t)}$+ c.c., where $\mathbf{q}_{0}$ and $\omega_{0}$  are the wave vector and frequency of the   field. To account for  the adiabatic switching of the external fields, we introduce an inverse adiabatic switch-on
rate $\tau$ in a clean system. The
analytic continuation then reads $i\omega_{0}\rightarrow \omega_{0}+i\tau^{-1}$, $i\omega\rightarrow 3\omega_{0}+3i\tau^{-1}$~\cite{PhysRevB.97.235446}, and $i\Omega_{l}\rightarrow l\omega_{0}+il\tau^{-1}$
 for the $l$-th order current $\hat{j}_{\mu}^{(l)}(\mathbf{q},t)$ which carries 
$\mathbf{Q}_l=l\mathbf{q}_0$. 
For a conventional crystalline system described by a one-body Hamiltonian, the exact Green's function above can be expanded in the following Dyson series~\cite{fjaerestad2013introduction,zhang2025quantum}
\begin{eqnarray}\label{05}
\mathcal {G}(\mathbf{k},i\omega_n;\mathbf{k}-\mathbf{q'},i\omega_n-i\omega')&=&G(\mathbf{k},i\omega_n)\delta_{\mathbf{q'},0}\delta_{\omega',0}+G(\mathbf{k},i\omega_n)H^{'}G(\mathbf{k}-\mathbf{q'},i\omega_n-i\omega')\nonumber\\&&+G(\mathbf{k},i\omega_n)H^{'}G(\mathbf{k}-\mathbf{q}_0,i\omega_n-i\omega_0)H^{'}
 G(\mathbf{k}-\mathbf{q'},i\omega_n-i\omega')\nonumber\\&&+G(\mathbf{k},i\omega_n)H^{'}G(\mathbf{k}-2\mathbf{q}_0,i\omega_n-2i\omega_0)H^{'}
 G(\mathbf{k}-\mathbf{q'},i\omega_n-i\omega')
 \nonumber\\&&+
G(\mathbf{k},i\omega_n)H^{'}G(\mathbf{k}-\mathbf{q}_0,i\omega_n-i\omega_0)H^{'}G(\mathbf{k}-2\mathbf{q}_{0},i\omega_n-2i\omega_{0})\nonumber\\&&\times  H^{'}
 G(\mathbf{k}-\mathbf{q'},i\omega_n-i\omega')+O(\mathbf{A}^4),
\end{eqnarray}
where 
\begin{equation}\label{06}
G(\mathbf{k},i\omega_n)=\sum_a \frac{|\psi_a(\mathbf{k})\rangle\langle \psi_a(\mathbf{k})|}{i\omega_n+\mu-\varepsilon_a(\mathbf{k})},
\end{equation} 
 is the unperturbed Green's function and $\varepsilon_a(\mathbf{k})$ is the band energy. Note that, after Fourier transforming the exact Green's function, the explicit imaginary time
dependence of the interaction Hamiltonian in Eq.~(\ref{05}) is absorbed into the
frequency transfer at each vertex.
The expectation value of the third-order current then takes the form
\begin{eqnarray}\label{q7}
\langle \hat{j}_{\mu}(3\mathbf{q}_0,3i\omega_0) \rangle=\frac{1}{\beta}\sum_{\mathbf{k},i\omega_n}\mathrm{Tr}\big[\hat{j}_{\mu}^{(0)}(\mathbf{q})\mathcal {G}^{(3)}+\hat{j}_{\mu}^{(1)}(\mathbf{q},i\omega_0)\mathcal {G}^{(2)}+\hat{j}_{\mu}^{(2)}(\mathbf{q},2i\omega_0)\mathcal {G}^{(1)}+\hat{j}_{\mu}^{(3)}(\mathbf{q},3i\omega_0)\mathcal {G}^{(0)}\big].\nonumber\\
\end{eqnarray}
Here, $\hat{j}^{(l)}_{\mu}(\mathbf{q},i\Omega_l)$ denotes the frequency Fourier transform of the $l$-th order current introduced in Eq.~(\ref{e3}),
\begin{eqnarray}\label{7}
\mathcal {G}^{(0)}&=&G^{[0,0]},
~\mathcal {G}^{(1)}=G^{[0,0]}H^{(1)}G^{[1,1]}, \nonumber\\\mathcal {G}^{(2)}&=&G^{[0,0]}H^{(2)}G^{[2,2]}+G^{[0,0]}H^{(1)}G^{[1,1]}H^{(1)}
G^{[2,2]}, \nonumber\\\mathcal {G}^{(3)} &=&G^{[0,0]}H^{(3)}G^{[3,3]}+G^{[0,0]}H^{(1)}G^{[1,1]}H^{(2)}
G^{[3,3]}+G^{[0,0]}H^{(2)}G^{[2,2]}H^{(1)}
G^{[3,3]}\nonumber\\&&
+G^{[0,0]}H^{(1)}G^{[1,1]}H^{(1)} G^{[2,2]} H^{(1)}
G^{[3,3]},
\end{eqnarray}
and $G^{[h,r]}\equiv G(\mathbf{k}-h\mathbf{q}_0,i\omega_n-ri\omega_0)$.
%The full Green's function in Eq.~(\ref{04}) can be expanded in powers of the vector potential as $\sum_l\mathcal {G}(\mathbf{k},i\omega_n;\mathbf{k}-\mathbf{q}+\mathbf{q}_l,i\omega_n-i\omega+\omega_l)=\mathcal {G}^{(0)}+\mathcal {G}^{(1)}+\mathcal {G}^{(2)}+\mathcal {G}^{(3)}+O(\mathbf{A}^4)$, in which
%\begin{eqnarray}\label{7}
%\mathcal {G}^{(0)}&=&G^{[0]},
%~\mathcal {G}^{(1)}=G^{[0]}H^{(1)}G^{[1]}, \nonumber\\\mathcal {G}^{(2)}&=&G^{[0]}H^{(2)}G^{[2]}+G^{[0]}H^{(1)}G^{[1]}H^{(1)}
%G^{[2]}, \nonumber\\\mathcal {G}^{(3)} &=&G^{[0]}H^{(3)}G^{[3]}+G^{[0]}H^{(1)}G^{[1]}H^{(2)}
%G^{[3]}+G^{[0]}H^{(2)}G^{[2]}H^{(1)}
%G^{[3]}\nonumber\\&&
%+G^{[0]}H^{(1)}G^{[1]}H^{(1)} G^{[2]} H^{(1)}
%G^{[3]}.
%\end{eqnarray}
%Here, $G^{[c]}\equiv G(\mathbf{k}-c\mathbf{q}_0,i\omega_n-ci\omega_0)$.
The $l$-th order current vertex connects $\mathbf{k}$ to $\mathbf{k}-(3-l)\mathbf{q}_0$, while the associated Green's function $\mathcal {G}^{(3-l)}$ carries the wavevector transfer $(3-l)\mathbf{q}_0$.

The  expectation value of the current,  given in Eqs.~\eqref{04} and \eqref{q7}, is actually expressed in terms of the Bloch wavefunction. We now replace the Bloch wavefunction with its periodic part in the matrix elements of both  the current operator and the interaction Hamiltonian. Using Eqs.~\eqref{e1} and \eqref{e3}, we obtain
\begin{eqnarray}\label{110}
\langle \psi_a(\mathbf{k}-3\mathbf{q}_0)|\hat{j}^{(0)}_{\mu}(\mathbf{q})|\psi_b(\mathbf{k})\rangle&=&\langle u_a(\mathbf{k}-3\mathbf{q}_0)|-\frac{e}{2V} \big[\hat{v}_{\mu}(\mathbf{k})+\hat{v}_{\mu}(\mathbf{k}-3\mathbf{q}_0)\big]|u_b(\mathbf{k})\rangle\nonumber\\&\equiv&\langle u_a(\mathbf{k}-3\mathbf{q}_0)|\hat{j}^{[0]}_{\mu}(\mathbf{k}-3\mathbf{q}_0,\mathbf{k})|u_b(\mathbf{k})\rangle,
\end{eqnarray}
\begin{eqnarray}\label{11}
\langle \psi_a(\mathbf{k}-2\mathbf{q}_{0})|\hat{j}^{(1)}_{\mu}(\mathbf{q},i\omega_0)|\psi_b(\mathbf{k})\rangle&=&\langle u_a(\mathbf{k}-2\mathbf{q}_{0})|-\frac{e^2}{4V} A_{\nu}(\mathbf{q}_{0},\omega_{0})\big[\hat{h}_{\mu\nu}(\mathbf{k})+\hat{h}_{\mu\nu}(\mathbf{k}+\mathbf{q}_0)\nonumber\\&&+\hat{h}_{\mu\nu}(\mathbf{k}-2\mathbf{q}_0)+\hat{h}_{\mu\nu}(\mathbf{k}-3\mathbf{q}_0)\big]|u_b(\mathbf{k})\rangle\nonumber\\&\equiv&\langle u_a(\mathbf{k}-2\mathbf{q}_{0})|\hat{j}^{[1]}_{\mu}(\mathbf{k}-2\mathbf{q}_{0},\mathbf{k})|u_b(\mathbf{k})\rangle,
\end{eqnarray}
\begin{eqnarray}\label{12}
\langle \psi_a(\mathbf{k}-\mathbf{q}_0)|\hat{j}^{(2)}_{\mu}(\mathbf{q},2i\omega_0)|\psi_b(\mathbf{k})\rangle&=&\langle u_a(\mathbf{k}-\mathbf{q}_0)|-\frac{e^3}{16V} A_{\nu}(\mathbf{q}_0,\omega_0)A_{\gamma}(\mathbf{q}_0,\omega_0)\big[\hat{h}_{\mu\nu\gamma}(\mathbf{k})\nonumber\\&&+2\hat{h}_{\mu\nu\gamma}(\mathbf{k}+\mathbf{q}_0)+\hat{h}_{\mu\nu\gamma}(\mathbf{k}+2\mathbf{q}_0)+\hat{h}_{\mu\nu\gamma}(\mathbf{k}-3\mathbf{q}_0)\nonumber\\&&+2\hat{h}_{\mu\nu\gamma}(\mathbf{k}-2\mathbf{q}_0)+\hat{h}_{\mu\nu\gamma}(\mathbf{k}-\mathbf{q}_0)\big]|u_b(\mathbf{k})\rangle\nonumber\\&\equiv&\langle u_a(\mathbf{k}-\mathbf{q}_0)|\hat{j}^{[2]}_{\mu}(\mathbf{k}-\mathbf{q}_0,\mathbf{k})|u_b(\mathbf{k})\rangle,
\end{eqnarray}
\begin{eqnarray}\label{13}
\langle \psi_a(\mathbf{k})|\hat{j}^{(3)}_{\mu}(\mathbf{q},3i\omega_0)|\psi_b(\mathbf{k})\rangle&=&\langle u_a(\mathbf{k})|-\frac{e^4}{96V} A_{\nu}(\mathbf{q}_0,\omega_0)A_{\gamma}(\mathbf{q}_0,\omega_0)A_{\delta}(\mathbf{q}_0,\omega_0)\big[ 2\hat{h}_{\mu\nu\gamma\delta}(\mathbf{k})\nonumber\\&&+\hat{h}_{\mu\nu\gamma\delta}(\mathbf{k}+3\mathbf{q}_0)+\hat{h}_{\mu\nu\gamma\delta}(\mathbf{k}-3\mathbf{q}_0)+3\hat{h}_{\mu\nu\gamma\delta}(\mathbf{k}+\mathbf{q}_0)\nonumber\\&&+3\hat{h}_{\mu\nu\gamma\delta}(\mathbf{k}-\mathbf{q}_0)+3\hat{h}_{\mu\nu\gamma\delta}(\mathbf{k}+2\mathbf{q}_0)+3\hat{h}_{\mu\nu\gamma\delta}(\mathbf{k}-2\mathbf{q}_0)\big]|u_b(\mathbf{k})\rangle\nonumber\\&\equiv&\langle u_a(\mathbf{k})|\hat{j}^{[3]}_{\mu}(\mathbf{k},\mathbf{k})|u_b(\mathbf{k})\rangle,
\end{eqnarray}
and 
\begin{eqnarray}\label{08}
\langle \psi_a(\mathbf{k})|H^{(1)}|\psi_b(\mathbf{k}-\mathbf{q}_0)\rangle&=&\langle u_a(\mathbf{k})|\frac{e}{2} A_{\nu}(\mathbf{q}_0,\omega_0)\big[\hat{v}_{\nu}(\mathbf{k})+ \hat{v}_{\nu}(\mathbf{k}-\mathbf{q}_0)\big]|u_b(\mathbf{k}-\mathbf{q}_0)\rangle\nonumber\\&\equiv&\langle u_a(\mathbf{k})|H^{[1]}(\mathbf{k},\mathbf{k}-\mathbf{q}_0)|u_b(\mathbf{k}-\mathbf{q}_0)\rangle,
\end{eqnarray}
\begin{eqnarray}\label{09}
\langle \psi_a(\mathbf{k})|H^{(2)}|\psi_b(\mathbf{k}-2\mathbf{q}_{0})\rangle&=&\langle u_a(\mathbf{k})|\frac{e^2}{8} A_{\nu}(\mathbf{q}_0,\omega_0)A_{\gamma}(\mathbf{q}_0,\omega_0)\big[\hat{h}_{\nu\gamma}(\mathbf{k})\nonumber\\&&+2\hat{h}_{\nu\gamma}(\mathbf{k}-\mathbf{q}_0)+\hat{h}_{\nu\gamma}(\mathbf{k}-2\mathbf{q}_0)\big]|u_b(\mathbf{k}-2\mathbf{q}_{0})\rangle\nonumber\\&\equiv&\langle u_a(\mathbf{k})|H^{[2]}(\mathbf{k},\mathbf{k}-2\mathbf{q}_{0})|u_b(\mathbf{k}-2\mathbf{q}_{0})\rangle,
\end{eqnarray}
\begin{eqnarray}\label{10}
\langle \psi_a(\mathbf{k})|H^{(3)}|\psi_b(\mathbf{k}-3\mathbf{q}_0)\rangle&=&\langle u_a(\mathbf{k})|\frac{e^3}{48} A_{\nu}(\mathbf{q}_0,\omega_0)A_{\gamma}(\mathbf{q}_0,\omega_0)A_{\delta}(\mathbf{q}_0,\omega_0)\nonumber\\&&\times\big[\hat{h}_{\nu\gamma\delta}(\mathbf{k})+3\hat{h}_{\nu\gamma\delta}(\mathbf{k}-\mathbf{q}_0)+3\hat{h}_{\nu\gamma\delta}(\mathbf{k}-2\mathbf{q}_0)\nonumber\\&&+\hat{h}_{\nu\gamma\delta}(\mathbf{k}-3\mathbf{q}_0)\big]|u_b(\mathbf{k}-3\mathbf{q}_0)\rangle\nonumber\\&\equiv&\langle u_a(\mathbf{k})|H^{[3]}(\mathbf{k},\mathbf{k}-3\mathbf{q}_0)|u_b(\mathbf{k}-3\mathbf{q}_0)\rangle,
\end{eqnarray}
where 
$\hat{h}_{\mu\nu\cdots}(\mathbf{k})= e^{-i\mathbf{k}\cdot \mathbf{r}}\hat{h}_{\mu\nu\cdots}e^{i\mathbf{k}\cdot \mathbf{r}}=-ie^{-i\mathbf{k}\cdot \mathbf{r}}[r_{\mu},\hat{h}_{\nu\cdots}]e^{i\mathbf{k}\cdot \mathbf{r}}=\partial_{k_{\mu}}\hat{h}_{\nu\cdots}(\mathbf{k})$. In particular,
$\hat{v}_{\mu}(\mathbf{k})= e^{-i\mathbf{k}\cdot \mathbf{r}}\hat{v}_{\mu}e^{i\mathbf{k}\cdot \mathbf{r}}=\partial_{k_{\mu}}H_0({\mathbf{k}})$, and
$H_0({\mathbf{k}})=e^{-i\mathbf{k}\cdot \mathbf{r}}H_0e^{i\mathbf{k}\cdot \mathbf{r}}$  satisfies the eigenvalue equation $H_0({\mathbf{k}})|u_a(\mathbf{k})\rangle=\varepsilon_a({\mathbf{k}})|u_a(\mathbf{k})\rangle$.
%which yields the relation $\langle u_b(\mathbf{k})\vert \hat{v}_{\mu}(\mathbf{k})\vert  u_a(\mathbf{k})\rangle=\varepsilon_{ab}\langle u_b(\mathbf{k})\vert \partial_{\mu}  u_a(\mathbf{k})\rangle+v_{a\mu}\delta_{ab}$. Here, \varepsilon_{ab}
%In the above analysis, we omit the time-dependent factors
%$e^{-i\omega_0 t}$ in the vector potential, as they merely reflect energy conservation and the conductivity is defined as the coefficient relating the induced current to the external fields with these factors factored out.

As a consequence, the third-order current in Eq.~\eqref{q7} can be rewritten in terms of the periodic part of the Bloch wavefunction as
\begin{eqnarray}\label{q8}
\langle \hat{j}_{\mu}(3\mathbf{q}_0,3i\omega_0) \rangle&=&\frac{1}{\beta}\sum_{\mathbf{k},i\omega_n}\mathrm{Tr}\bigg[\hat{j}^{[3]}_{\mu}(\mathbf{k},\mathbf{k})G^{[0,0]}+\hat{j}^{[2]}_{\mu}(\mathbf{k}-\mathbf{q}_0,\mathbf{k})G^{[0,0]}H^{[1]}(\mathbf{k},\mathbf{k}-\mathbf{q}_0)G^{[1,1]}\nonumber\\&&+\hat{j}_{\mu}^{[1]}(\mathbf{k}-2\mathbf{q}_{0},\mathbf{k})G^{[0,0]}H^{[2]}(\mathbf{k},\mathbf{k}-2\mathbf{q}_{0})G^{[2,2]}\nonumber\\&&+\hat{j}_{\mu}^{[1]}(\mathbf{k}-2\mathbf{q}_{0},\mathbf{k})G^{[0,0]}H^{[1]}(\mathbf{k},\mathbf{k}-\mathbf{q}_{0})G^{[1,1]}H^{[1]}(\mathbf{k}-\mathbf{q}_{0},\mathbf{k}-2\mathbf{q}_{0})G^{[2,2]}\nonumber\\&&+\hat{j}_{\mu}^{[0]}(\mathbf{k}-3\mathbf{q}_0,\mathbf{k})G^{[0,0]}H^{[3]}(\mathbf{k},\mathbf{k}-3\mathbf{q}_0)G^{[3,3]}\nonumber\\&&+\hat{j}_{\mu}^{[0]}(\mathbf{k}-3\mathbf{q}_0,\mathbf{k})G^{[0,0]}H^{[1]}(\mathbf{k},\mathbf{k}-\mathbf{q}_0)G^{[1,1]}H^{[2]}(\mathbf{k}-\mathbf{q}_0,\mathbf{k}-3\mathbf{q}_0)
G^{[3,3]}\nonumber\\&&+\hat{j}_{\mu}^{[0]}(\mathbf{k}-3\mathbf{q}_0,\mathbf{k})G^{[0,0]}H^{[2]}(\mathbf{k},\mathbf{k}-2\mathbf{q}_{0})G^{[2,2]}H^{[1]}(\mathbf{k}-2\mathbf{q}_{0},\mathbf{k}-3\mathbf{q}_0)
 G^{[3,3]}\nonumber\\&&
 +\hat{j}_{\mu}^{[0]}(\mathbf{k}-3\mathbf{q}_0,\mathbf{k})G^{[0,0]}H^{[1]}(\mathbf{k},\mathbf{k}-\mathbf{q}_0)G^{[1,1]} H^{[1]}(\mathbf{k}-\mathbf{q}_0,\mathbf{k}-2\mathbf{q}_{0}) \nonumber\\&&\times G^{[2,2]}H^{[1]}(\mathbf{k}-2\mathbf{q}_{0},\mathbf{k}-3\mathbf{q}_0)
 G^{[3,3]}\bigg].
\end{eqnarray}
Here, $G^{[0,0]}$ is now expanded in the periodic Bloch states as $\sum_a |u_a(\mathbf{k})\rangle\langle u_a(\mathbf{k})|/[i\omega_n+\mu-\varepsilon_a(\mathbf{k})]$.
The above result provides an expression for the third-harmonic electromagnetic response, which incorporates the wave vector and frequency of the external field.

\section{Third-harmonic current of a transverse electromagnetic  wave}
\begin{figure}
  \centering
  \includegraphics[width=\textwidth]{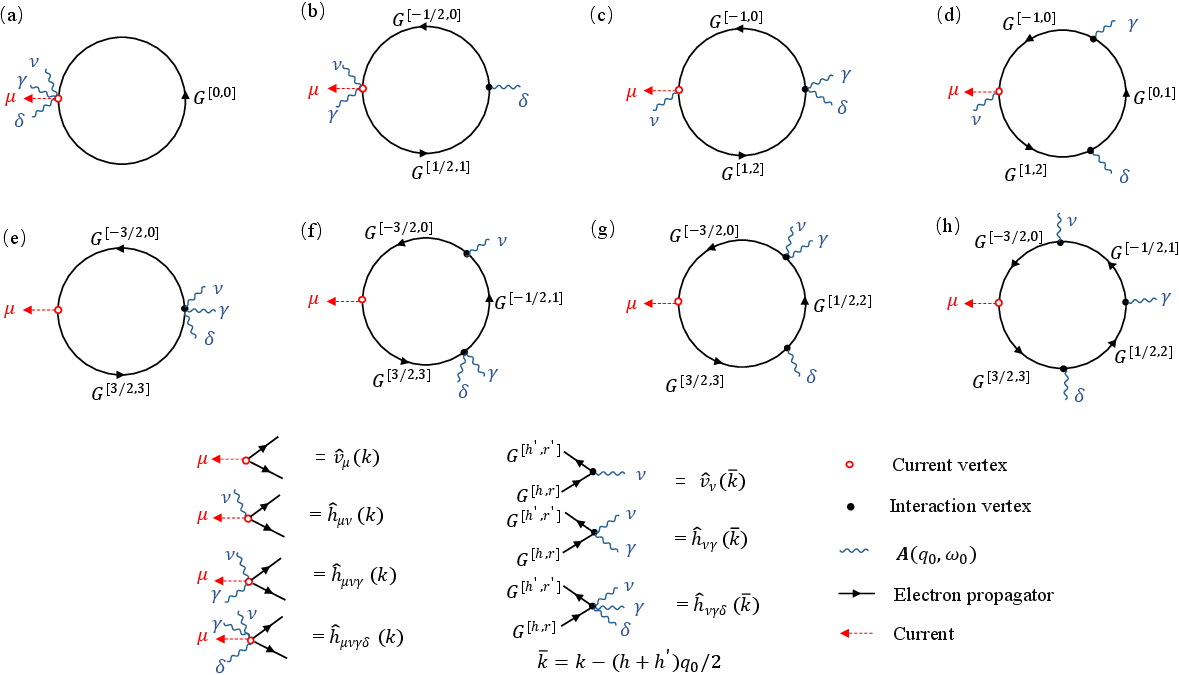}
  \caption{The diagrams of the third-harmonic electromagnetic response.
  %Circled crosses and red dashed lines denote the measured-current insertion,
  %filled vertices denote light-matter interactions, and blue wavy lines denote
  %the vector potential. Solid lines carry the labelled electron momentum and
 % Matsubara frequency. 
  Panels (a)--(h) correspond respectively to the eight terms in  Eq.~(\ref{q9}), with associated symmetry factors $1/3!$, $1/2$, $1/2$, $1$, $1/3!$, $1/2$, $1/2$, and $1$. The last line diagrams give the Feynman rules for the response.}
  \label{fig:third-harmonic-response}
\end{figure}

Using the Green's function formalism developed above, we next consider the nonreciprocal ac magnetotransport, i.e., the third-harmonic current generated by a single transverse electromagnetic mode of wave vector \(\mathbf q_0\) and frequency $\omega_0$. We focus on the contribution to the current at  $(3\mathbf q_0,3\omega_0)$ that is linear in $\mathbf q_0$. 
Inserting the matrix elements of the current operator and the interaction Hamiltonian into Eq.~\eqref{q8}, using the translational invariance in wave vector, and neglecting terms beyond first order in $\mathbf{q}_0$, we obtain 
\begin{eqnarray}\label{q9}
\langle \hat{j}_{\mu}(3\mathbf{q}_0,3i\omega_0) \rangle&=&-\frac{e^4}{6\beta V}\sum_{\mathbf{k},i\omega_n}\mathrm{Tr}\bigg[\hat{h}_{\mu\nu\gamma\delta}(\mathbf{k})G^{[0,0]}+3\hat{h}_{\mu\nu\gamma}(\mathbf{k})G^{[-\frac{1}{2},0]}\hat{v}_{\delta}(\mathbf{k})G^{[\frac{1}{2},1]}\nonumber\\&&+3\hat{h}_{\mu\nu}(\mathbf{k})G^{[-1,0]}\hat{h}_{\gamma\delta}(\mathbf{k})G^{[1,2]}+6\hat{h}_{\mu\nu}(\mathbf{k})G^{[-1,0]}\hat{v}_{\gamma}\big(\mathbf{k}+\frac{\mathbf{q}_0}{2}\big)G^{[0,1]}\hat{v}_{\delta}\big(\mathbf{k}-\frac{\mathbf{q}_0}{2}\big)G^{[1,2]}\nonumber\\&&
+\hat{v}_{\mu}(\mathbf{k})G^{[-\frac{3}{2},0]}\hat{h}_{\nu\gamma\delta}(\mathbf{k})G^{[\frac{3}{2},3]}+3\hat{v}_{\mu}(\mathbf{k})G^{[-\frac{3}{2},0]}\hat{v}_{\nu}(\mathbf{k}+\mathbf{q}_0)G^{[-\frac{1}{2},1]}\hat{h}_{\gamma\delta}\big(\mathbf{k}-\frac{\mathbf{q}_0}{2}\big)G^{[\frac{3}{2},3]}\nonumber\\&&+3\hat{v}_{\mu}(\mathbf{k})G^{[-\frac{3}{2},0]}\hat{h}_{\nu\gamma}\big(\mathbf{k}+\frac{\mathbf{q}_0}{2}\big)G^{[\frac{1}{2},2]}\hat{v}_{\delta}(\mathbf{k}-\mathbf{q}_0)G^{[\frac{3}{2},3]}\nonumber\\&&+6\hat{v}_{\mu}(\mathbf{k})G^{[-\frac{3}{2},0]}\hat{v}_{\nu}(\mathbf{k}+\mathbf{q}_0)G^{[-\frac{1}{2},1]}\hat{v}_{\gamma}(\mathbf{k})G^{[\frac{1}{2},2]}\hat{v}_{\delta}(\mathbf{k}-\mathbf{q}_0)G^{[\frac{3}{2},3]}\bigg]\nonumber\\&&\times A_{\nu}(\mathbf{q}_0,\omega_0)A_{\gamma}
(\mathbf{q}_0,\omega_0)A_{\delta}(\mathbf{q}_0,\omega_0)+O(\mathbf{q}^2_0).
\end{eqnarray}
The eight corresponding  Feynman diagrams are shown in Fig.~\ref{fig:third-harmonic-response}. In the spatially uniform field limit, i.e., $\mathbf{q}_0=0$, the current in the above equation reduces to the third-harmonic generation studied in Ref.~\cite{parker2019diagrammatic}. 
Since the external fields are switched on adiabatically, the vector potential is related to the electric field via  $\mathbf{A}(\mathbf{q}_0,\omega_0)=\mathbf{E}(\mathbf{q}_0,\omega_0)/i(\omega_0+i\tau^{-1})$. 
The current can be rewritten as  $\langle \hat{j}_{\mu}(3\mathbf{q}_0,3i\omega_0) \rangle=\Pi_{\mu\nu\gamma\delta}{E}_{\nu}(\mathbf{q}_0,\omega_0){E}_{\gamma}(\mathbf{q}_0,\omega_0){A}_{\delta}(\mathbf{q}_0,\omega_0)/\big[-(\omega_0+i\tau^{-1})^2\big]$, where $\Pi_{\mu\nu\gamma\delta}$ denotes the coefficient of third-order current $\langle \hat{j}_{\mu}(3\mathbf{q}_0,3i\omega_0) \rangle$ associated with the vector potential product $A_{\nu}(\mathbf{q}_0,\omega_0)A_{\gamma}
(\mathbf{q}_0,\omega_0)A_{\delta}(\mathbf{q}_0,\omega_0)$.
We retain the term in $\Pi_{\mu\nu\gamma\delta}$ that is linear in $\mathbf{q}_0$, which allows the vector potential ${A}_{\delta}(\mathbf{q}_0,\omega_0)$ to be converted into  the magnetic field $B(\mathbf{q}_0,\omega_0)=i\mathbf{q}_0 \times \mathbf{A}(\mathbf{q}_0,\omega_0)$. 
We note that due to the permutation symmetry of the indices $\nu, \gamma$, and $\delta$ in the  vector potential product, $\Pi_{\mu\nu\gamma\delta}$ is symmetric under exchange of its last three indices.

It can be seen that the first term in Eq.~(\ref{q9}) is independent of the wave vector $\mathbf{q}_0$ and is therefore irrelevant to magnetotransport. For the remaining seven terms, we perform the Matsubara frequency summation over the Green’s functions as:
\begin{eqnarray}\label{t10}
\frac{1}{\beta}\sum_{i\omega_n}\frac{1}{i\omega_n-E_a}\frac{1}{i\omega_n-i\omega_1-E_b}=\frac{f_a-f_b}{E_a-E_b-i\omega_1},
\end{eqnarray}
\begin{eqnarray}\label{t11}
&&\frac{1}{\beta}\sum_{i\omega_n}\frac{1}{i\omega_n-E_a}\frac{1}{i\omega_n-i\omega_1-E_b}\frac{1}{i\omega_n-i\omega_2-E_c}\nonumber\\&&=\frac{1}{E_a-E_b-i\omega_1}\bigg[\frac{f_a-f_c}{E_a-E_c-i\omega_2}-\frac{f_b-f_c}{E_b-E_c-i(\omega_2-\omega_1)}\bigg],
\end{eqnarray}
and
\begin{eqnarray}\label{t12}
&&\frac{1}{\beta}\sum_{i\omega_n}\frac{1}{i\omega_n-E_a}\frac{1}{i\omega_n-i\omega_1-E_b}\frac{1}{i\omega_n-i\omega_2-E_c}\nonumber\frac{1}{i\omega_n-i\omega_3-E_d}\nonumber\\&&=\frac{f_a}{(E_a-E_b-i\omega_1)(E_a-E_c-i\omega_2)(E_a-E_d-i\omega_3)}\nonumber\\&&-\frac{f_b}{(E_a-E_b-i\omega_1)[E_b-E_c-i(\omega_2-\omega_1)][E_b-E_d-i(\omega_3-\omega_1)]}\nonumber\\&&+\frac{f_c}{(E_a-E_c-i\omega_2)[E_b-E_c-i(\omega_2-\omega_1)][E_c-E_d-i(\omega_3-\omega_2)]}\nonumber\\&&-\frac{f_d}{(E_a-E_d-i\omega_3)[E_b-E_d-i(\omega_3-\omega_1)][E_c-E_d-i(\omega_3-\omega_2)]},
\end{eqnarray}
where $E_a=\varepsilon_a(\mathbf{k})-\mu$, $E_b=\varepsilon_b(\mathbf{k}-\mathbf{q}_1)-\mu$, $E_c=\varepsilon_c(\mathbf{k}-\mathbf{q}_2)-\mu$, $E_d=\varepsilon_d(\mathbf{k}-\mathbf{q}_3)-\mu$, and
$f_\alpha=1/\big[e^{\beta E_\alpha}+1\big]$ refers to the Fermi-Dirac distribution function.
We now specialize our analysis to a two-band system. In the two-band setup, the band indices of each Green’s function can take only two values, $a=\pm$. This yields the following possibilities: two Green’s functions with band index combinations
 $aa$ and $ab$, corresponding to cases (b), (c), and (e)  in Fig.~\ref{fig:third-harmonic-response}; three Green’s functions with combinations $aaa, aab, aba$, and $abb$, corresponding to cases  (d), (f), and (g); and four Green’s functions with combinations $aaaa, aaab, aaba, aabb, abaa, abab, abba$, and $abbb$, corresponding to case (h). We differentiate the result with respect to $q_{0_{\eta}}$, perform the analytic continuation  $i\omega_{0}\rightarrow \omega_{0}+i\tau^{-1}$, and set $\omega_{0}=0$ for the dc limit. After expanding the resulting expression in powers of  $\tau$,  we obtain four contributions corresponding to orders $\tau^3$, $\tau^2$, $\tau^1$, and $\tau^0$, respectively.

\subsection{$\tau^3$ contribution}
The contribution scaling as $\tau^3$ is given by
\begin{eqnarray}\label{q10}
\langle \hat{j}_{\mu}(3\mathbf{q}_0,3\omega_0) \rangle&=&-\frac{i\tau^3e^4}{6V}\sum_{\mathbf{k},a }\partial_{\eta}f_a\mathrm{Sym}_{\mu\nu\gamma\delta}\big(4v_{a\mu}\partial_{\nu}\partial_{\gamma}v_{a\delta}+3\partial_{\mu}v_{a\nu}\partial_{\gamma}v_{a\delta}\big)\nonumber\\&&\times q_{0_{\eta}}{E}_{\nu}(\mathbf{q}_0,\omega_0){E}_{\gamma}(\mathbf{q}_0,\omega_0){A}_{\delta}(\mathbf{q}_0,\omega_0),
\end{eqnarray}
where
%$\sigma^{(3)}_{\mu\nu\gamma}$ denotes $\langle \hat{j}_{\mu}(3\mathbf{q}_0,3i\omega_0) \rangle/[{E}_{\nu}(\mathbf{q}_0,\omega_0){E}_{\gamma}(\mathbf{q}_0,\omega_0)]$ with a $\tau^3$ scaling,  
%$[d\mathbf{k}]\equiv d^n\mathbf{k}/(2\pi)^n$, 
$\partial_{\mu}\equiv\partial_{k_{\mu}}$, $v_{a\mu}=\partial_{\mu}\varepsilon_a({\mathbf{k}})$  is the group velocity, and $\mathrm{Sym}_{\mu\nu\gamma\delta}$ refers to the average over all permutations of its four indices, such as  $\mathrm{Sym}_{\mu\nu\gamma\delta}(\partial_{\mu}v_{a\nu}\partial_{\gamma}v_{a\delta})=(\partial_{\mu}v_{a\nu}\partial_{\gamma}v_{a\delta}+\partial_{\mu}v_{a\gamma}\partial_{\nu}v_{a\delta}+\partial_{\mu}v_{a\delta}\partial_{\gamma}v_{a\nu})/3$.
In this paper we adopt the Coulomb gauge, in which the vector potential and the magnetic field are related by $A_{\delta}(\mathbf{q}_0,\omega_0)=i\epsilon_{\delta\xi\rho}{q_0}_{\xi}B_{\rho}(\mathbf{q}_0,\omega_0)/{\mathbf{q}^2_0}$. 
%Taking the wave vector $\mathbf{q}_0$ is to be only along the $\eta$-axis, 
Then the result derived above reduces to
\begin{eqnarray}\label{q11}
\sigma^{(3)}_{\mu\nu\gamma\rho}&=&\frac{\tau^3e^4}{6V}n_{\eta}n_{\xi}\epsilon_{\delta\xi\rho}\sum_{\mathbf{k}, a }\partial_{\eta}f_a\mathrm{Sym}_{\mu\nu\gamma\delta}\big(4v_{a\mu}\partial_{\nu}\partial_{\gamma}v_{a\delta}+3\partial_{\mu}v_{a\nu}\partial_{\gamma}v_{a\delta}\big),
\end{eqnarray}
where  $\sigma^{(3)}_{\mu\nu\gamma\rho}$ denotes the conductivity  with a $\tau^3$ scaling and $n_{\eta}={q_0}_{\eta}/|\mathbf{q}_0|$. 
For a fixed propagation direction and polarization, all three input fields in the wave vector linear third-harmonic current belong to the same mode. Consequently, the magnetic field and electric field contributions share the same field dependence, and the measured conductivity describes their combined response.
Because the velocity is odd  under both time reversal ($\mathcal{T}$) and spatial inversion ($\mathcal{P}$), the integrand is an odd function under either operation. Consequently, both symmetries must be broken for the response to be nonzero.
In addition, the response kernel $\mathcal{K}_{\mu\nu\gamma\delta}\equiv \tau^2{q_0}_{\eta}\mathrm{lim}_{\omega_0\rightarrow0}\partial_{q_{0_\eta}}\Pi_{\mu\nu\gamma\delta}|_{\mathbf{q}_0=0}$, 
which relates the third-order current to $E_{\nu}(\mathbf{q}_0,\omega_0)E_{\gamma}
(\mathbf{q}_0,\omega_0)A_{\delta}(\mathbf{q}_0,\omega_0)$ and is appropriate to the integrand of the conductivity $\sigma^{(3)}_{\mu\nu\gamma\rho}$, is fully symmetric under exchange of the indices  
$\mu$, $\nu$, $\gamma$, and $\delta$.
This symmetry identifies this term as an extrinsic nonlinear Ohmic response~\cite{SciPostPhysCore.5.3.039}. For ac magnetotransport, we classify the Ohmic and Hall responses using $\mathcal{K}^{(O)}_{\mu\nu\gamma\delta}=\mathrm{Sym}_{\mu\nu\gamma\delta}\mathcal{K}_{\mu\nu\gamma\delta}$ which is fully symmetric, and the remaining Hall part $\mathcal{K}^{(H)}_{\mu\nu\gamma\delta}=\mathcal{K}_{\mu\nu\gamma\delta}-\mathcal{K}^{(O)}_{\mu\nu\gamma\delta}$.
%rather than using the conductivity that relate  the third-order current to $E_{\nu}(\mathbf{q}_0,\omega_0)E_{\gamma}
%(\mathbf{q}_0,\omega_0)$. The latter classification  involves only the indices $\mu$, $\nu$, and $\gamma$, which makes the resulting Ohmic and Hall responses  considerably more complex. 
%Nevertheless, for the  $\tau^3$ contribution, both classifications yield the same Ohmic response. 
Note that $\partial_{\mu}v_{a\nu}$ 
in  Eq.~(\ref{q11}) can be written as 
$\langle u_a(\mathbf{k})|\partial_{\mu}\hat{v}_{\nu}(\mathbf{k})|u_a(\mathbf{k})\rangle
+2\sum_{b\ne a}g_{\mu\nu}\varepsilon_{ab}$, where
$g_{\mu\nu}=\mathrm{Re}\langle \partial_{\mu}u_a(\mathbf{k})|u_b(\mathbf{k})\rangle\langle u_b(\mathbf{k})|\partial_{\nu}u_a(\mathbf{k})\rangle$ denotes  the quantum metric~\cite{provost1980riemannian,zhang2022revealing} and  $\varepsilon_{ab}\equiv\varepsilon_{a}-\varepsilon_{b}$ is the energy difference between bands $a$ and $b$. Thus the $\tau^3$ term includes interband contributions that are represented by the quantum metric, as shown within the semiclassical Boltzmann approach~\cite{Tazai2025}, in which a term similar to $\partial_{\mu}v_{a\nu}\partial_{\gamma}v_{a\delta}$ appears  but with a different index contraction.

\subsection{$\tau^2$ contribution}
The $\tau^2$ contribution follows from the same procedure and reads
\begin{eqnarray}\label{q12}
\sigma^{(2)}_{\mu\nu\gamma\rho}&=&\frac{\tau^2e^4}{4V}n_{\eta}n_{\xi}\epsilon_{\delta\xi\rho}\sum_{\mathbf{k}, a \neq b}\mathrm{Sym}_{\nu\gamma\delta}\bigg[\partial_{\gamma}f_a\partial_{\delta}\big(v_{\Sigma\mu}F^{a}_{\nu\eta}
+v_{\Sigma\nu}F^{a}_{\eta\mu}
+v_{\Sigma\eta}F^{a}_{\mu\nu}\big)\nonumber\\&&+
\partial_{\eta}f_a\big(\varepsilon_{ab}\partial_\gamma\partial_\delta F^{a}_{\mu\nu}-\partial_\gamma v_{\Sigma\delta}F^{a}_{\mu\nu}
-2v_{\Sigma\gamma}\partial_\delta F^{a}_{\mu\nu}
\big)\bigg],
\end{eqnarray}
where $v_{\Sigma\mu}=v_{a\mu}+v_{b\mu}$ and $F^{a}_{\mu\nu}=-2\operatorname{Im}\langle \partial_{\mu}u_a(\mathbf{k})\vert  u_b(\mathbf{k})\rangle \langle u_b(\mathbf{k})\vert  \partial_{\nu} u_a(\mathbf{k})\rangle$ is the Berry curvature.
In a two-dimensional system, the first term in this equation vanishes
identically, since no nonzero totally antisymmetric rank-3 tensor exists in
two dimensions. For a two-band system without an overall energy shift,
i.e., $v_{\Sigma\mu}=0$, the $\tau^2$ contribution above reduces to %$\sigma^{(2)}_{\mu\nu\gamma\rho}=(\epsilon_{\delta\eta\rho}\tau^2e^4/4)\sum_{a \neq b}\int [d\mathbf{k}]\mathrm{Sym}_{\nu\gamma\delta}\partial_{\eta}f_a\varepsilon_{ab}\partial_\gamma\partial_\delta F^{ab}_{\mu\nu}$.
\begin{equation}
  \sigma^{(2)}_{\mu\nu\gamma\rho}
  = \frac{\tau^2e^4}{4V}n_{\eta}n_{\xi}\epsilon_{\delta\xi\rho}\sum_{\mathbf{k},a\neq b}\partial_{\eta}f_a
    \varepsilon_{ab}
    \mathrm{Sym}_{\nu\gamma\delta}\big(
\partial_{\gamma}\partial_{\delta}F^{a}_{\mu\nu}\big).
\end{equation}
The Berry curvature is odd under time reversal, so the  corresponding integrand is even under $\mathcal{T}$. This $\tau^2$ contribution
 therefore survives under  time-reversal symmetry. 
 This also follows more directly from the following transformation properties: under $\mathcal{T}$~\cite{PhysRevB.110.195131}, $\mathbf{j}\rightarrow-\mathbf{j}$, $\tau\rightarrow-\tau$, $\mathbf{E}\rightarrow\mathbf{E}$, and $\mathbf{B}\rightarrow-\mathbf{B}$, hence  the $\tau^2$ and $\tau^0$
contributions are allowed in a $\mathcal{T}$ symmetric system, whereas the
$\tau^3$ and $\tau^1$ contributions require broken time-reversal symmetry.
By contrast, under $\mathcal{P}$,  $\mathbf{j}\rightarrow-\mathbf{j}$, $\tau\rightarrow\tau$, $\mathbf{E}\rightarrow-\mathbf{E}$, and $\mathbf{B}\rightarrow\mathbf{B}$,
therefore, all  contributions to the nonreciprocal
magnetotransport  require broken spatial inversion symmetry.
The response kernel $\mathcal{K}_{\mu\nu\gamma\delta}$ of this $\tau^2$ contribution satisfies $\mathrm{Sym}_{\mu\nu\gamma\delta}
 \mathcal{K}_{\mu\nu\gamma\delta}=0$, which identifies it as a pure Hall response.
 It can be seen that the $\tau^2$ contribution involves the Berry curvature, in agreement with earlier results ~\cite{liu2025intrinsic,PhysRevB.105.045421}. However, the explicit form of
 our  fully quantum-theoretical result differs from the forms obtained within the semiclassical Boltzmann transport formalism~\cite{liu2025intrinsic,PhysRevB.105.045421}. The discrepancy arises from the different field configurations considered. In our calculation, the electric and magnetic fields are generated by the same applied vector potential and are related by $\mathbf B(\mathbf{q}_0,\omega_0)=\mathbf q_0\times\mathbf E(\mathbf{q}_0,\omega_0)/(\omega_0+i/\tau)$, so the electric and magnetic fields are necessarily perpendicular. By contrast, the Boltzmann treatments consider the current quadratic in a uniform dc electric field~\cite{liu2025intrinsic} or in a uniform ac electric field~\cite{PhysRevB.105.045421}, subject to an independently applied static magnetic field, where the two fields are independent and may be parallel. Likewise, in the density matrix approach of Ref.~\cite{PhysRevB.109.085202}, the static magnetic field is introduced independently of the electric field.

\subsection{$\tau^1$ contribution}
Analogously, the $\tau^1$ term is obtained as
\begin{eqnarray}\label{q14}
\sigma^{(1)}_{\mu\nu\gamma\rho}&=&\frac{\tau e^4}{4V}n_{\eta}n_{\xi}\epsilon_{\delta\xi\rho}\sum_{\mathbf{k}, a \neq b}\mathrm{Sym}_{\nu\gamma\delta}\bigg\{\partial_{\gamma}f_a\big[2\partial_{\mu}\big(v_{\Sigma\delta}\mathcal{G}^a_{\eta\nu}-v_{\Sigma\eta}\mathcal{G}^a_{\nu\delta}\big)+3\partial_{\delta}\big(2v_{\Sigma\eta}\mathcal{G}^a_{\mu\nu}\nonumber\\&&-v_{\Sigma\mu}\mathcal{G}^a_{\eta\nu}-v_{\Sigma\nu}\mathcal{G}^a_{\eta\mu}\big)\big]+
\partial_{\eta}f_a\big[3\varepsilon_{ab}\partial_{\gamma}\partial_{\delta}\mathcal{G}^a_{\mu\nu}-\varepsilon_{ab}\partial_{\mu}\partial_{\delta}\mathcal{G}^a_{\nu\gamma}-3\partial_{\gamma}\big(v_{\Sigma\delta}\mathcal{G}^a_{\mu\nu}\big)\nonumber\\&&+\partial_{\mu}\big(v_{\Sigma\delta}\mathcal{G}^a_{\nu\gamma}\big)-3v_{\Sigma\gamma}\partial_{\delta}\mathcal{G}^a_{\mu\nu}+v_{\Sigma\mu}\partial_{\delta}\mathcal{G}^a_{\nu\gamma}
\big]\bigg\}.
\end{eqnarray}
Here, $\mathcal{G}^a_{\mu\nu}=2g_{\mu\nu}/\varepsilon_{ab}$ is the band-energy normalized quantum metric.   
In the absence of an overall energy shift in the two-band system ($v_{\Sigma\mu}=0$), the $\tau^1$ contribution simplifies to
\begin{eqnarray}\label{q15}
\sigma^{(1)}_{\mu\nu\gamma\rho}&=&\frac{\tau e^4}{4V}n_{\eta}n_{\xi}\epsilon_{\delta\xi\rho}\sum_{\mathbf{k}, a \neq b}\partial_{\eta}f_a\varepsilon_{ab}\mathrm{Sym}_{\nu\gamma\delta}
\big(3\partial_{\gamma}\partial_{\delta}\mathcal{G}^a_{\mu\nu}-\partial_{\mu}\partial_{\delta}\mathcal{G}^a_{\nu\gamma}\big),
\end{eqnarray}
which can be decomposed into an Ohmic part and a Hall part. The Ohmic part, symmetric in $\mu$, $\nu$, $\gamma$, and $\delta$, reads
\begin{eqnarray}\label{q16}
\sigma^{(1, O)}_{\mu\nu\gamma\rho}&=&\frac{\tau e^4}{2V}n_{\eta}n_{\xi}\epsilon_{\delta\xi\rho}\sum_{\mathbf{k}, a \neq b}\partial_{\eta}f_a\varepsilon_{ab}\mathrm{Sym}_{\mu\nu\gamma\delta}\big(
\partial_{\gamma}\partial_{\delta}\mathcal{G}^a_{\mu\nu}
\big),
\end{eqnarray}
and the Hall part is given by
\begin{eqnarray}
\sigma^{(1, H)}_{\mu\nu\gamma\rho}
=\frac{\tau e^4}{2V}n_{\eta}n_{\xi}\epsilon_{\delta\xi\rho}\sum_{\mathbf{k}, a \neq b}
\partial_{\eta}f_a\varepsilon_{ab}
\mathrm{Sym}_{\nu\gamma\delta}
\big[
\partial_\delta
\big(\partial_{\gamma} \mathcal{G}^a_{\mu\nu}
-\partial_{\mu} \mathcal{G}^a_{\nu\gamma}
\big)\big].
\end{eqnarray}
Since the quantum metric is even under both $\mathcal{T}$ and $\mathcal{P}$, the above integrand is odd under both symmetries. Consequently,  this $\tau^{1}$ contribution can be nonzero only when both symmetries are broken. %This is consistent with our previous analysis based on how the electromagnetic field and the relaxation time transform under $\mathcal{T}$ and $\mathcal{P}$.
We show that the $\tau^{1}$ contribution to the nonreciprocal magnetotransport is governed by the band-energy normalized quantum metric. A related geometric contribution with the same $\tau \mathbf{E}^{2}\mathbf{B}$ scaling was obtained within the semiclassical Boltzmann approach  for the nonlinear planar Hall response of tilted Weyl semimetals~\cite{PhysRevResearch.5.043156}. 
Nevertheless, the two results are  not equivalent, since they applied an in-plane static magnetic field and a dc electric field  directly rather than introducing an ac electromagnetic field.
%enters through the wave vector, as noted in above subsection, and the dc limit is taken only after analytic continuation. 
%Beside, for two-dimensional system, the magnetic filed in our case is out of plane.

\subsection{$\tau^0$ contribution}
The contribution independent of \(\tau\) takes the form
\begin{eqnarray}\label{xq15}
\sigma^{(0)}_{\mu\nu\gamma\rho}
&=&-\frac{e^4}{2V}n_\eta n_\xi\epsilon_{\delta\xi\rho}
\sum_{\mathbf k,a\ne b}
\mathrm{Sym}_{\nu\gamma\delta}
\big(
\partial_\eta f_a\mathcal F_{\mu\nu\gamma\delta}
-\partial_\nu f_a\mathcal U_{\mu\eta\gamma\delta}
+\partial_\mu f_a\mathcal H_{\eta\nu\gamma\delta}
\big),
\end{eqnarray}
where $\mathcal F_{\mu\nu\gamma\delta}=3(\varepsilon_{ab}\partial_\gamma-v_{\Sigma\gamma})
\partial_\delta\bar F^{a}_{\mu\nu}-9(\varepsilon_{ab}\partial_\delta-v_{\Sigma\delta})
\bar T^a_{\mu\nu\gamma}+(\varepsilon_{ab}\partial_\mu-v_{\Sigma\mu})
\bar T^a_{\nu\gamma\delta}$,  
 $\mathcal U_{\mu\eta\gamma\delta}=3\big[
(v_{\Sigma\gamma}\partial_\eta
-3v_{\Sigma\eta}\partial_\gamma)\bar F^{a}_{\mu\delta}
+v_{\Sigma\gamma}\partial_\delta\bar F^{a}_{\mu\eta}
+v_{\Sigma\mu}\partial_\gamma\bar F^{a}_{\eta\delta}-6v_{\Sigma\gamma}\bar T^a_{\mu\eta\delta}
+9v_{\Sigma\eta}\bar T^a_{\mu\gamma\delta}
-3v_{\Sigma\mu}\bar T^a_{\eta\gamma\delta}+\frac{3}{2}(\partial_\gamma v_{\Sigma\delta})\bar F^{a}_{\mu\eta}
-2(\partial_\gamma v_{\Sigma\eta})\bar F^{a}_{\mu\delta}\big]$, and $\mathcal H_{\eta \nu\gamma\delta}
=
3(v_{\Sigma\eta}\bar T^a_{\nu\gamma\delta}-
v_{\Sigma\delta}\bar T^a_{\eta\nu\gamma}
)
-\frac{1}{2}(\partial_\gamma v_{\Sigma_\delta})
\bar F^{a}_{\eta\nu}$, with $
\bar F^{a}_{\mu\nu}=F^{a}_{\mu\nu}/\varepsilon_{ab}^2, 
\bar T^a_{\mu\nu\gamma}=T^a_{\mu\nu\gamma}/\varepsilon_{ab}^2$. Here,  $ T^a_{\mu\nu\gamma}=\mathrm{Sym}_{\mu\nu\gamma}\mathrm{Im}c^a_{\mu;\nu\gamma}$ is conventionally  termed as the skewness tensor~\cite{qscv-qxqt}. It is the fully symmetric part of the imaginary component of the quantum geometric connection $ c^a_{\mu;\nu\gamma}=
\mathrm{Tr}(P_a\partial_\mu P_a\partial_\nu\partial_\gamma P_a)$~\cite{qscv-qxqt, PhysRevLett.126.156602},
where $P_a=|u_a(\mathbf{k})\rangle\langle u_a(\mathbf{k})|$ is the projector. When the sum of the two band energies is momentum independent, i.e., $v_{\Sigma\mu}=0$, the above intrinsic  contribution reduces  to
\begin{eqnarray}
\sigma^{(0)}_{\mu\nu\gamma\rho}
&=&-\frac{e^4}{2V}
n_\eta n_\xi\epsilon_{\delta\xi\rho}\sum_{\mathbf k,a\ne b}\partial_\eta f_a \varepsilon_{ab}
\mathrm{Sym}_{\nu\gamma\delta}
\big(3\partial_\gamma
\partial_\delta\bar F^{a}_{\mu\nu}-9\partial_\delta
\bar T^a_{\mu\nu\gamma}+\partial_\mu
\bar T^a_{\nu\gamma\delta}\big),
\end{eqnarray}
whose Ohmic and Hall parts are given by 
\begin{eqnarray}
\sigma^{(0,O)}_{\mu\nu\gamma\rho}
&=&\frac{4e^4}{V}n_\eta n_\xi\epsilon_{\delta\xi\rho}
\sum_{\mathbf k,a\ne b}\partial_\eta f_a \varepsilon_{ab}
\mathrm{Sym}_{\mu\nu\gamma\delta}
\partial_\mu
\bar T^a_{\nu\gamma\delta},\nonumber\\
\sigma^{(0,H)}_{\mu\nu\gamma\rho}
&=&-\frac{3e^4}{2V}n_\eta n_\xi\epsilon_{\delta\xi\rho}
\sum_{\mathbf k,a\ne b}\partial_\eta f_a \varepsilon_{ab}
\mathrm{Sym}_{\nu\gamma\delta}
\big(\partial_\gamma
\partial_\delta\bar F^{a}_{\mu\nu}-\partial_\nu
\bar T^a_{\mu\gamma\delta}+\partial_\mu
\bar T^a_{\nu\gamma\delta}\big),
\end{eqnarray}
respectively.
Since the  skewness tensor $\bar T^a_{\mu\gamma\delta}$ is even under $\mathcal{T}$ and odd under  $\mathcal{P}$,  this intrinsic response is allowed in a $\mathcal{T}$-symmetric system but requires $\mathcal{P}$ to be broken, as expected for the intrinsic contribution.
Related but distinct results on the intrinsic contribution to nonreciprocal magnetotransport were obtained within semiclassical theory for the nonlinear planar Hall transport in a static in-plane magnetic field~\cite{PhysRevLett.130.126303,PhysRevB.108.075155,PhysRevB.111.075145,qdvf-q7w9}. In that approach, the dc Hall response was expressed in terms of the Berry connection polarizability dipole, its magnetic field susceptibility and the band magnetic moment. Here we instead derive the orbital response from the wave vector dependence of the response. The result is expressed by the Berry curvature and the skewness tensor, both weighted by  $1/\varepsilon_{ab}^{2}$, the inverse square of the energy gap.
%For a strictly two-dimensional system with orbital minimal coupling, only the perpendicular component of an independently applied uniform static magnetic field contributes to the \(E^2B\) current. 
For the field configurations considered here, if the system is strictly two-dimensional and only orbital minimal coupling is retained, a uniform in-plane magnetic field threads no flux through the plane, and the in-plane vector potential can be gauged away. Consequently, the   response derived here vanishes for such an in-plane magnetic field, and  the out of plane component of magnetic field  contributes~\cite{zhang2023nonlinear,zhang2025quantum,zhang2026nonlinear}. However, if spin Zeeman coupling is included, it can yield a finite response in an in-plane magnetic field, as in Refs.~\cite{PhysRevLett.130.126303,PhysRevB.108.075155}.
Note that for the obliquely incident wave, the in-plane electric field can vary across the sample even when \(B_z=0\), which allows a wave vector linear current at \(3\omega_0\).

\section{Second-harmonic current in a static magnetic field}
\begin{figure}
  \centering
  \includegraphics[width=\textwidth]{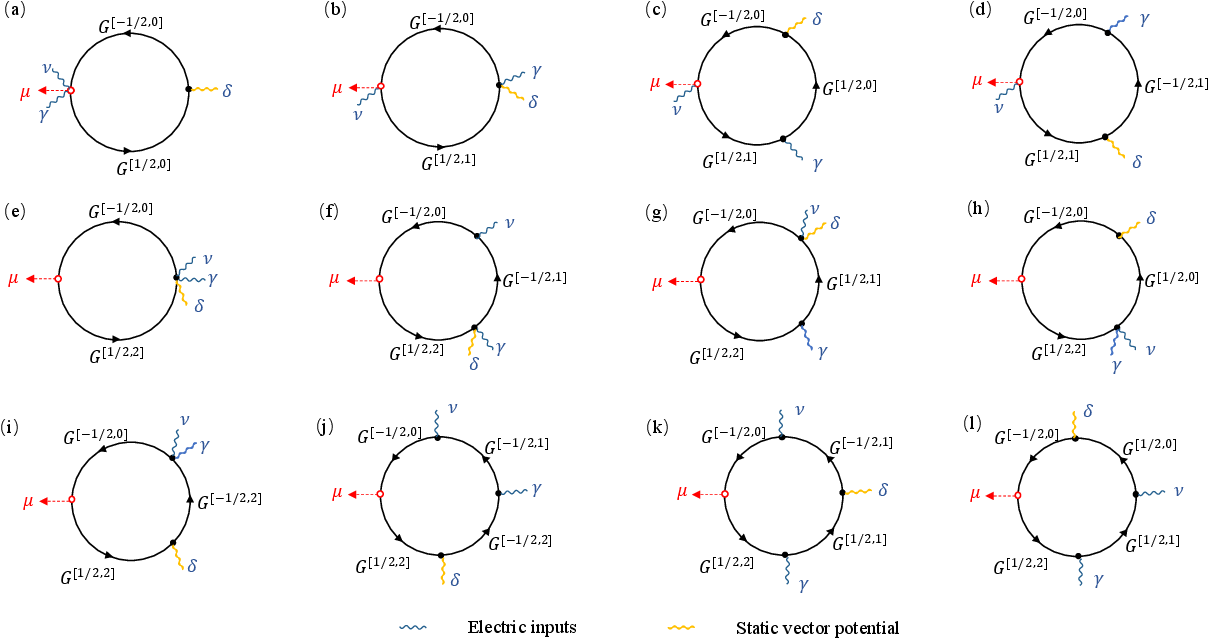}
  \caption{Diagrams for the response to an ac electric field and a static magnetic field.
  Panels (a)--(l) correspond, in order, to the twelve terms in  Eq.~(\ref{sq}), with relative weight $1/2$, $1$, $1$, $1$, $1/2$,  $1$,  $1$, $1/2$, $1/2$,  $1$,  $1$, and $1$. The diagrammatic rules are the same as those in Fig.~\ref{fig:third-harmonic-response}.}
  \label{fig:response to ac electric}
\end{figure}

We now consider nonreciprocal magnetotransport in a static magnetic field, driven by a spatially uniform ac electric field of frequency \(\omega_0\) together with an independently applied static magnetic field. The total vector potential is $\mathbf{A}=\mathbf{A}(\omega_{0})e^{-i\omega_{0}t}$+ $\mathbf{A}(\mathbf{q}_{0})e^{i\mathbf{q}_{0}\cdot\mathbf{r}}$. The current quadratic in the electric field and linear in the magnetic field oscillates at \(2\omega_0\). We represent the static field by a vector potential at wave vector \(\mathbf q_0\), with \(\mathbf B(\mathbf q_0)=i\mathbf q_0\times\mathbf A(\mathbf q_0)\), and take the long-wavelength limit after extracting the term linear in \(\mathbf q_0\). For this field configuration, the expectation value of the current in Eq.~(\ref{04})  becomes
\begin{eqnarray}\label{s04}
\langle \hat{j}_{\mu}(\mathbf{q}_0,2i\omega_0) \rangle=\frac{1}{\beta}\sum_{\mathbf{k},i\omega_n,\mathcal{M},\mathcal{E}}\mathrm{Tr}\big[\hat{j}_{\mu}(\mathbf{q}_0,\mathcal{E}i\omega_0) \mathcal {G}(\mathbf{k},i\omega_n;\mathbf{k}-(1-\mathcal{M})\mathbf{q}_0,i\omega_n-(2-\mathcal{E})i\omega_0)\big],
\end{eqnarray}
where $\mathcal{M}\mathbf{q}_0$ and $\mathcal{E}\omega_0$ denote, respectively, the wave vector and frequency carried by the input vector potentials, with the integers
$\mathcal{M}=0,1$ and $\mathcal{E}=0,1,2$. 
%counting the corresponding legs attached to the current vertex.
The nonzero matrix elements of the interaction Hamiltonian and  the current operator,
evaluated in the basis of the periodic parts of the Bloch wave functions, now take the form
\begin{eqnarray}\label{s05}
H^{[0,1]}(\mathbf k,\mathbf k)
&=&e A_\nu(\omega_{0})\hat v_\nu(\mathbf k),\nonumber\\
H^{[1,0]}(\mathbf k,\mathbf k-\mathbf q_0)
&=&\frac e2 A_\nu(\mathbf{q}_{0})
[\hat v_\nu(\mathbf k)+\hat v_\nu(\mathbf k-\mathbf q_0)],\nonumber\\
H^{[0,2]}(\mathbf k,\mathbf k)
&=&\frac{e^2}{2}A_\nu(\omega_{0}) A_\gamma(\omega_{0})\hat h_{\nu\gamma}(\mathbf k),\nonumber\\
H^{[1,1]}(\mathbf k,\mathbf k-\mathbf q_0)
&=&\frac{e^2}{2}A_\nu(\omega_{0}) A_\gamma(\mathbf{q}_0)
[\hat h_{\nu\gamma}(\mathbf k)+\hat h_{\nu\gamma}(\mathbf k-\mathbf q_0)],\nonumber\\
H^{[1,2]}(\mathbf k,\mathbf k-\mathbf q_0)
&=&\frac{e^3}{4}A_\nu(\omega_{0}) A_\gamma(\omega_{0}) A_\delta(\mathbf q_0)
[\hat h_{\nu\gamma\delta}(\mathbf k)
+\hat h_{\nu\gamma\delta}(\mathbf k-\mathbf q_0)],
\end{eqnarray}
and
\begin{eqnarray}\label{s06}
\hat{j}^{[0,0]}_{\mu}(\mathbf k-\mathbf q_0,\mathbf k)
&=&-\frac e{2V}
[\hat v_\mu(\mathbf k)+\hat v_\mu(\mathbf k-\mathbf q_0)],\nonumber\\
\hat{j}^{[0,1]}_{\mu}(\mathbf k-\mathbf q_0,\mathbf k)
&=&-\frac{e^2}{2V}A_\nu(\omega_{0})
[\hat h_{\mu\nu}(\mathbf k)+\hat h_{\mu\nu}(\mathbf k-\mathbf q_0)],\nonumber\\
\hat{j}^{[1,0]}_{\mu}(\mathbf k,\mathbf k)
&=&-\frac{e^2}{4V}A_\nu(\mathbf{q}_{0})
[2\hat h_{\mu\nu}(\mathbf k)
+\hat h_{\mu\nu}(\mathbf k+\mathbf q_0)
+\hat h_{\mu\nu}(\mathbf k-\mathbf q_0)],\nonumber\\
\hat{j}^{[0,2]}_{\mu}(\mathbf k-\mathbf q_0,\mathbf k)
&=&-\frac{e^3}{4V}A_\nu(\omega_{0}) A_\gamma(\omega_{0})
[\hat h_{\mu\nu\gamma}(\mathbf k)
+\hat h_{\mu\nu\gamma}(\mathbf k-\mathbf q_0)],\nonumber\\
\hat{j}^{[1,1]}_{\mu}(\mathbf k,\mathbf k)
&=&-\frac{e^3}{4V}A_\nu(\omega_{0}) A_\gamma(\mathbf q_0)
[2\hat h_{\mu\nu\gamma}(\mathbf k)
+\hat h_{\mu\nu\gamma}(\mathbf k+\mathbf q_0)
+\hat h_{\mu\nu\gamma}(\mathbf k-\mathbf q_0)],\nonumber\\
\hat{j}^{[1,2]}_{\mu}(\mathbf k,\mathbf k)
&=&-\frac{e^4}{8V}A_\nu(\omega_{0}) A_\gamma(\omega_{0}) A_\delta(\mathbf q_0)
[2\hat h_{\mu\nu\gamma\delta}(\mathbf k)
+\hat h_{\mu\nu\gamma\delta}(\mathbf k+\mathbf q_0)
+\hat h_{\mu\nu\gamma\delta}(\mathbf k-\mathbf q_0)].\nonumber\\
\end{eqnarray}
Here, the superscripts in square brackets denote $[\mathcal{M},\mathcal{E}]$.
Expanding the exact Green's function in Eq.~(\ref{s04}) in a Dyson series and working in the basis of the periodic parts of the Bloch wave functions, we can write the expectation value of the current as
\begin{eqnarray}\label{sq7}
\langle \hat{j}_{\mu}(\mathbf{q}_0,2i\omega_0) \rangle&=&\frac{1}{\beta}\sum_{\mathbf{k},i\omega_n}\mathrm{Tr}\big[\hat{j}^{[0,0]}_{\mu}(\mathbf k-\mathbf q_0,\mathbf k)\mathcal {G}^{(1,2)}+\hat{j}^{[0,1]}_{\mu}(\mathbf k-\mathbf q_0,\mathbf k)\mathcal {G}^{(1,1)}+\hat{j}^{[1,0]}_{\mu}(\mathbf k,\mathbf k)\mathcal {G}^{(0,2)}\nonumber\\&&+\hat{j}^{[0,2]}_{\mu}(\mathbf k-\mathbf q_0,\mathbf k)
\mathcal {G}^{(1,0)}+\hat{j}^{[1,1]}_{\mu}(\mathbf k,\mathbf k)
\mathcal {G}^{(0,1)}+
\hat{j}^{[1,2]}_{\mu}(\mathbf k,\mathbf k)\mathcal {G}^{(0,0)}\big],
\end{eqnarray}
where 
\begin{eqnarray}\label{s7}
\mathcal {G}^{(0,0)}&=&G^{[0,0]},
~\mathcal {G}^{(0,1)}=G^{[0,0]}H^{[0,1]}(\mathbf k,\mathbf k)G^{[0,1]}, ~\mathcal {G}^{(1,0)}=G^{[0,0]}H^{[1,0]}(\mathbf k,\mathbf k-\mathbf q_0)G^{[1,0]}, \nonumber\\\mathcal {G}^{(0,2)}&=&G^{[0,0]}\big\{H^{[0,2]}(\mathbf k,\mathbf k)+H^{[0,1]}(\mathbf k,\mathbf k)G^{[0,1]}H^{[0,1]}(\mathbf k,\mathbf k)
\big\}G^{[0,2]}, \nonumber\\\mathcal {G}^{(1,1)} &=&G^{[0,0]}\big\{H^{[1,1]}(\mathbf k,\mathbf k-\mathbf q_0)+H^{[0,1]}(\mathbf k,\mathbf k)G^{[0,1]}H^{[1,0]}(\mathbf k,\mathbf k-\mathbf q_0)
\nonumber\\&&+H^{[1,0]}(\mathbf k,\mathbf k-\mathbf q_0)G^{[1,0]}H^{[0,1]}(\mathbf k-\mathbf q_0,\mathbf k-\mathbf q_0)\big\}
G^{[1,1]},\nonumber\\
{G}^{(1,2)} &=&G^{[0,0]}\big\{H^{[1,2]}(\mathbf k,\mathbf k-\mathbf q_0)+H^{[0,1]}(\mathbf k,\mathbf k)G^{[0,1]}H^{[0,1]}(\mathbf k,\mathbf k)G^{[0,2]}H^{[1,0]}(\mathbf k,\mathbf k-\mathbf q_0)
\nonumber\\&&+H^{[1,1]}(\mathbf k,\mathbf k-\mathbf q_0)G^{[1,1]}H^{[0,1]}(\mathbf k-\mathbf q_0,\mathbf k-\mathbf q_0)+H^{[0,1]}(\mathbf k,\mathbf k)G^{[0,1]}H^{[1,1]}(\mathbf k,\mathbf k-\mathbf q_0)\nonumber\\&&+H^{[1,0]}(\mathbf k,\mathbf k-\mathbf q_0)G^{[1,0]}H^{[0,2]}(\mathbf k-\mathbf q_0,\mathbf k-\mathbf q_0)+H^{[0,2]}(\mathbf k,\mathbf k)G^{[0,2]}H^{[1,0]}(\mathbf k,\mathbf k-\mathbf q_0)\nonumber\\&&+H^{[0,1]}(\mathbf k,\mathbf k)G^{[0,1]}H^{[1,0]}(\mathbf k,\mathbf k-\mathbf q_0)G^{[1,1]}H^{[0,1]}(\mathbf k-\mathbf q_0,\mathbf k-\mathbf q_0)\nonumber\\&&+H^{[1,0]}(\mathbf k,\mathbf k-\mathbf q_0)G^{[1,0]}H^{[0,1]}(\mathbf k-\mathbf q_0,\mathbf k-\mathbf q_0)G^{[1,1]}H^{[0,1]}(\mathbf k-\mathbf q_0,\mathbf k-\mathbf q_0)\big\}
G^{[1,2]}.
\end{eqnarray}
Substituting the matrix elements from Eqs.~(\ref{s05}) and (\ref{s06}) into Eq.~(\ref{sq7}) and shifting the wave vector in the integral, we obtain terms linear in \(\mathbf{q}_{0}\)
\begin{eqnarray}\label{sq}
\langle \hat j_\mu(\mathbf  q_0,2i\omega_0)\rangle|_{L}
&= &-\frac{e^4}{\beta V}A_\nu(\omega_0) A_\gamma(\omega_0) A_\delta(\mathbf q_0)
  \sum_{\mathbf k,i\omega_n}\operatorname{Tr}\big[\frac{1}{2}\hat h_{\mu\nu\gamma}(\mathbf  k)G^{[-\frac{1}{2},0]}\hat v_{\delta}(\mathbf  k)G^{[\frac{1}{2},0]} \nonumber\\
&&+\hat h_{\mu\nu}(\mathbf k)G^{[-\frac{1}{2},0]}\hat h_{\gamma\delta}(\mathbf k)G^{[\frac{1}{2},1]} +  \hat h_{\mu\nu}(\mathbf k)G^{[-\frac{1}{2},0]}\hat v_{\delta}(\mathbf k)G^{[\frac{1}{2},0]}\hat v_{\gamma}(\mathbf k-\frac{\mathbf q_0}{2})G^{[\frac{1}{2},1]}\nonumber\\
&&+ \hat h_{\mu\nu}(\mathbf k)G^{[-\frac{1}{2},0]}\hat v_{\gamma}(\mathbf k+\frac{\mathbf q_0}{2})G^{[-\frac{1}{2},1]}\hat v_{\delta}(\mathbf k)G^{[\frac{1}{2},1]}  +\frac{1}{2}\hat v_{\mu}(\mathbf k)G^{[-\frac{1}{2},0]}\hat h_{\nu\gamma\delta}(\mathbf k)G^{[\frac{1}{2},2]} \nonumber\\
&&+ \hat v_{\mu}(\mathbf k)G^{[-\frac{1}{2},0]}\hat v_{\nu}(\mathbf k+\frac{\mathbf q_0}{2})G^{[-\frac{1}{2},1]}\hat h_{\gamma\delta}(\mathbf k)G^{[\frac{1}{2},2]} \nonumber\\
&&+ \hat v_{\mu}(\mathbf k)G^{[-\frac{1}{2},0]}\hat h_{\nu\delta}(\mathbf k)G^{[\frac{1}{2},1]}\hat v_{\gamma}(\mathbf k-\frac{\mathbf q_0}{2})G^{[\frac{1}{2},2]} \nonumber\\
&&+ \frac{1}{2}\hat v_{\mu}(\mathbf k)G^{[-\frac{1}{2},0]}\hat v_{\delta}(\mathbf k)G^{[\frac{1}{2},0]}\hat h_{\nu\gamma}(\mathbf k-\frac{\mathbf q_0}{2})G^{[\frac{1}{2},2]} \nonumber\\
&&+\frac{1}{2} \hat v_{\mu}(\mathbf k)G^{[-\frac{1}{2},0]}\hat h_{\nu\gamma}(\mathbf k+\frac{\mathbf q_0}{2})G^{[-\frac{1}{2},2]}\hat v_{\delta}(\mathbf k)G^{[\frac{1}{2},2]} \nonumber\\
&&+ \hat v_{\mu}(\mathbf k)G^{[-\frac{1}{2},0]}\hat v_{\nu}(\mathbf k+\frac{\mathbf q_0}{2})G^{[-\frac{1}{2},1]}\hat v_{\gamma}(\mathbf k+\frac{\mathbf q_0}{2})G^{[-\frac{1}{2},2]}\hat v_{\delta}(\mathbf k)G^{[\frac{1}{2},2]} \nonumber\\
&&+ \hat v_{\mu}(\mathbf k)G^{[-\frac{1}{2},0]}\hat v_{\nu}(\mathbf k+\frac{\mathbf q_0}{2})G^{[-\frac{1}{2},1]}\hat v_{\delta}(\mathbf k)G^{[\frac{1}{2},1]}\hat v_{\gamma}(\mathbf k-\frac{\mathbf q_0}{2})G^{[\frac{1}{2},2]}\nonumber\\
&&+ \hat v_{\mu}(\mathbf k)G^{[-\frac{1}{2},0]}\hat v_{\delta}(\mathbf k)G^{[\frac{1}{2},0]}\hat v_{\nu}(\mathbf k-\frac{\mathbf q_0}{2})G^{[\frac{1}{2},1]}\hat v_{\gamma}(\mathbf k-\frac{\mathbf q_0}{2})G^{[\frac{1}{2},2]}\big].
\end{eqnarray}
Here, the subscript \(L\) denotes the part linear in the wave vector of the static magnetic input. 
The above equation comprises twelve terms, whose diagrammatic representations are given in Fig.~\ref{fig:response to ac electric}.

For distinct poles, the Matsubara sums in Eq.~(\ref{sq}) are given by
Eqs.~(\ref{t10})--(\ref{t12}). The static magnetic vertex can also produce coincident
poles, which we treat separately. 
For the same band at \(\mathbf q_0=0\), we define
\(G_r=(i\omega_n-E_a-ri\omega_0)^{-1}\).
The three-line sums for the two possible positions of the static insertion read
\begin{equation}
\frac{1}{\beta}\sum_{i\omega_n} G_0^2G_r=-\frac{f'_a}{ri\omega_0},\qquad
 \frac{1}{\beta}\sum_{i\omega_n} G_0G_r^2=\frac{f'_a}{ri\omega_0},
 \qquad
 \frac{1}{\beta}\sum_{i\omega_n} G_0G_1G_2=0,
\end{equation}
with $r=1,2$.
The four-line sums corresponding to Fig.~\ref{fig:response to ac electric} (j), (k), and (l) reduce, respectively, to
\begin{equation}
 \frac{1}{\beta}\sum_{i\omega_n} G_0G_1G_2^2=\frac{f'_a}{2(i\omega_0)^2},\qquad
 \frac{1}{\beta}\sum_{i\omega_n} G_0G_1^2G_2=-\frac{f'_a}{(i\omega_0)^2},\qquad
 \frac{1}{\beta}\sum_{i\omega_n} G_0^2G_1G_2=\frac{f'_a}{2(i\omega_0)^2}.
\end{equation}
Extracting the term linear in \(\mathbf q_0\) before the analytic continuation yields the cubic contribution given below. 

The $\tau^3$ contribution is 
\begin{eqnarray}\label{d7}
\sigma^{(3)}_{\mu\nu\gamma\rho}
=
\frac{\tau^3e^4}{V}\epsilon_{\delta\eta\rho}
\sum_{\mathbf k,a}
\partial_\eta f_a
\operatorname{Sym}_{\nu\gamma}
\bigg(\frac{1}{4} v_{a\mu}\partial_\nu \partial_\gamma v_{a\delta}+
\partial_\mu v_{a\nu}\partial_\gamma v_{a\delta}
\bigg).
\end{eqnarray}
Integrating the first term of the above expression by parts, we obtain the Ohmic contribution, defined as the part fully symmetric with respect to the indices $\mu, \nu$, and $\gamma$ in this static magnetotransport, and the Hall contribution, which are given, respectively, by
\begin{eqnarray}\label{d8}
\sigma^{(3,O)}_{\mu\nu\gamma\rho}
&=&
\frac{3\tau^3e^4}{4V}\epsilon_{\delta\eta\rho}
\sum_{\mathbf k,a}
\partial_\eta f_a
\operatorname{Sym}_{\mu\nu\gamma}
\big(
\partial_\mu v_{a\nu}\partial_\gamma v_{a\delta}
\big),\nonumber\\
\sigma^{(3,H)}_{\mu\nu\gamma\rho}
&=&
\frac{\tau^3e^4}{2V}\epsilon_{\delta\eta\rho}
\sum_{\mathbf k,a}
\partial_\eta f_a
\operatorname{Sym}_{\nu\gamma}
\big(
\partial_\mu v_{a\nu}\partial_\gamma v_{a\delta}-\partial_\nu v_{a\gamma}\partial_\mu v_{a\delta}
\big).
\end{eqnarray}
At the next lower order, the $\tau^2$ contribution reads
\begin{eqnarray}\label{d10}
\sigma^{(2)}_{\mu\nu\gamma\rho}
&=&
\frac{\tau^2e^4}{2V}
\sum_{\mathbf k,a}
 f^{'}_a
\operatorname{Sym}_{\nu\gamma}
\big[
M_{a\rho}\partial_\nu\partial_\gamma v_{a\mu} +\delta_{\nu\rho}\Omega_{a\xi}\partial_{\mu}(v_{a\xi}v_{a\gamma})\nonumber\\&&+v_{a\gamma}(\delta_{\mu\rho}\partial_{\nu}W_a-\partial_{\mu}\partial_{\nu}M_{a\rho}-2\Omega_{a\rho}\partial_{\nu}v_{a\mu}-v_{a\mu}\partial_{\nu}\Omega_{a\rho}+2\mathcal L_\rho F^a_{\mu\nu})
\big],
\end{eqnarray}
where $f^{'}_a=\partial_{\varepsilon_{a}(\mathbf k)}f_a$, $\delta_{\nu\rho}$ is the Kronecker symbol,
$\Omega_{a\rho}=\frac12\epsilon_{\rho \mu\nu}F^a_{\mu\nu}$, $W_a=\mathbf {v}_a\cdot \mathbf {\Omega}_a$, 
$M_{a\rho}
=\frac{\varepsilon_{ab}}{2}\Omega_{a\rho}$, and $eM_{a\rho}$ is  the $\rho$ component of the orbital magnetic moment, and $\mathcal L_\rho=\epsilon_{\mu\nu\rho}v_{\nu}\partial_{\mu}$ describes the deflection of electrons in momentum space by the Lorentz force.
For smooth, non-degenerate bands, the commonly considered longitudinal magnetochiral conductivity with $\mu=\nu=\gamma=s$ can be obtained from the above equation as $\sigma^{(2)}_{sss\rho}=\frac{\tau^2e^4}{2V}
\sum_{\mathbf k,a}
 f^{'}_a\partial_s \big[M_{a\rho}\partial_s v_{as}
-v_{as}\partial_s M_{a\rho}
-v_{as}^{2}\Omega_{a\rho}
+\frac{3}{2}\delta_{s\rho}v_{as}
W_a\big]$.
The $\tau^1$ contribution takes the form
\begin{eqnarray}\label{d11}
\sigma^{(1)}_{\mu\nu\gamma\rho}
&=&
\frac{\tau e^4}{V}
\sum_{\mathbf k,a}
\operatorname{Sym}_{\nu\gamma}
\bigg[\epsilon_{\delta\eta\rho}\partial_{\delta}f_a\big(F^a_{\mu\nu}F^a_{\gamma\eta}+2\mathcal{G}^a_{\mu\gamma}\partial_{\eta}v_{a\nu}+\frac{1}{4}\mathcal{G}^a_{\nu\gamma}\partial_{\eta}v_{a\mu}\big)\nonumber\\&&+\partial_{\nu}f_a(\partial_{\gamma}\Lambda^a_{
\mu\rho}-\partial_{\mu}\Lambda^a_{
\gamma\rho})-
f'_a M_{a\rho}\partial_\gamma F^a_{\mu\nu}
\bigg],
\end{eqnarray}
where $\Lambda^a_{
\mu\rho}=\epsilon_{\eta\delta\rho}(v_{\Sigma\delta}\mathcal{G}^a_{\mu\eta}+\partial_{\delta}g_{\mu\eta})/2$ corresponds to the magnetic field induced shift~\cite{PhysRevLett.112.166601}.
The corresponding  longitudinal  conductivity is given by $\sigma^{(1)}_{sss\rho}=\frac{9\tau e^4}{4V}
\sum_{\mathbf k,a}
\epsilon_{\delta\eta\rho}\partial_{\delta}f_a\mathcal{G}^a_{ss}\partial_{\eta}v_{as}$. The intrinsic contribution is obtained as
\begin{eqnarray}\label{d12}
\sigma^{(0)}_{\mu\nu\gamma\rho}
&=&\frac{e^4}{2V}\sum_{\mathbf k,a}f'_a
\operatorname{Sym}_{\nu\gamma}
(1-4\mathsf P_{\mu\nu})
\bigg\{
v_{a\mu}
\bigg[
\mathcal K^a_{\nu\gamma\rho}
+\frac{3}{2}
(\boldsymbol\nabla_{\mathbf k}\bar F^a_{\nu\gamma}
      \times\mathbf v_a)_\rho
\bigg]\nonumber\\&&
+\left(
M_{a\rho}\partial_\mu
+\delta_{\mu\rho}W_a
-v_{a\mu}\Omega_{a\rho}
\right)\mathcal{G}^a_{\nu\gamma}
\Bigg\}.
\end{eqnarray}
Here, $P_{\mu\nu}$ denotes the interchange of the indices $\mu$ and $\nu$ inside the brackets, and the mixed electric-magnetic coefficient in the response is $\mathcal K^a_{\nu\gamma\rho}=
\epsilon_{\rho \xi \lambda}\operatorname{Sym}_{\nu\gamma}
\left[
-\left(\partial_\lambda+\frac{3v_{\Sigma \lambda}}{\varepsilon_{ab}}\right)
\left(\frac{\operatorname{Im}c^a_{\nu;\gamma \xi}}{\varepsilon_{ab}}\right)
+\frac{F^a_{\gamma \xi}}{\varepsilon_{ab}}
\partial_{\nu}\left(\frac{v_{\Sigma \lambda}}{\varepsilon_{ab}}\right)
\right]$, with   the imaginary part of quantum geometric connection $\mathrm{Im}c^a_{\mu;\nu\gamma}=T^a_{\mu\nu \gamma}-\frac{1}{6}\left(\partial_\nu F^a_{\mu \gamma}+\partial_\gamma F^a_{\mu\nu}\right)$. The  corresponding longitudinal magnetochiral conductivity is $\sigma^{(0)}_{sss\rho}
=-\frac{3e^4}{2V}\sum_{\mathbf k,a} f'_a
\left[
v_{as}\big(\mathcal K^a_{ss\rho}-\Omega_{a\rho}\mathcal{G}^a_{ss}\big)
+M_{a\rho}\partial_s \mathcal{G}^a_{ss}
+\delta_{s\rho}W_a\mathcal{G}^a_{ss}
\right]$.

Note that Eqs.~(\ref{d7}) and (\ref{d10}) are different from the results in Refs.~\cite{Tazai2025,PhysRevB.105.045421,liu2025intrinsic}, which were obtained within the semiclassical  approach. The discrepancy arises from the different treatment of the second-harmonic frequency in the dc limit. We will discuss this point further in the next section.  
%In our approach, the analytic continuation \(2i\omega_0\to2\omega_0+2i/\tau\) is applied, which yields a relaxation time \(\tau/2\)   at , whereas the conventional steady state relaxation time approximation  assigns a lifetime factor \(\tau\) to the second-harmonic frequency in the same limit. This point is discussed further in the next section.
For a system lying in the $xy$ plane, only the perpendicular magnetic field $B_z$ contributes in the minimal substitution model, and $W_a$ vanishes identically. Consequently, for a two-dimensional system, the conductivities obtained above  describe the nonlinear out-of-plane, rather than in-plane~\cite{PhysRevResearch.5.043156, PhysRevLett.130.126303,PhysRevB.108.075155,PhysRevB.111.075145,qdvf-q7w9}, magnetotransport. Besides, our responses can be longitudinal (Ohmic) as well as Hall-like, rather than Hall-like alone.

\section{nonreciprocal static magnetotransport from semiclassical approach}
In this section, we investigate nonreciprocal static magnetotransport within the semiclassical framework. An independently applied static magnetic
field is present prior to switching on the two uniform ac electric fields, which takes the form  $E_{\nu}e^{st}$ with $s=-i(\omega_0+i/\tau)$. The magnetically shifted equilibrium distribution reads $f_B=f_a-eB_\rho M_{a\rho}f'_a+O(B^2)$.
To obtain the $\tau^3$ and $\tau^2$ contributions, it suffices to consider the equations of motion
\begin{eqnarray}\label{f1}
\mathbf {\dot r}&=&\nabla_\mathbf {k} \varepsilon_{aB}-\mathbf {\dot k}\times \mathbf{\Omega}_a,
\nonumber\\
\mathbf {\dot k}&=&-e(\mathbf{E}+\mathbf {\dot r}\times\mathbf B),
\end{eqnarray}
where $ \varepsilon_{aB}={\varepsilon}_a-eB_\rho M_{a\rho}$.
Within the semiclassical Boltzmann formalism, the transport current reads
$j_\mu=-\frac{e}{V}\sum_{\mathbf k,a}
D_{\mathrm{eff}}\,\dot r_\mu\,g,
$
where
$D_{\mathrm{eff}}
=1+e\mathbf B\cdot\widetilde{\boldsymbol\Omega}_a
$
is the phase space volume factor and \(\widetilde{\boldsymbol\Omega}_a\) denotes the Berry curvature including the field induced corrections at the order under
consideration. The equations of motion, Eq.~(\ref{f1}), involve only the unperturbed curvature, which  suffices here, thus at this stage \(D_{\mathrm{eff}}\) reduces to
\(D_{\mathrm{eff}}=1+e\mathbf B\cdot\boldsymbol\Omega_a\). The distribution function \(g\) obeys the Boltzmann
equation
\begin{eqnarray}\label{f2}
\partial_t g+\mathbf {\dot k}\cdot \nabla_\mathbf {k}g&=&-\frac{[g-f(\tilde \varepsilon_a)]}{\tau_{tr}}.
\end{eqnarray}
Here, $\tau_{tr}$ is the transport relaxation time and the energy shifts  $\tilde \varepsilon_a=\varepsilon_{aB}+\tilde \varepsilon^{(2)}_a+\tilde \varepsilon^{(3)}_a$ that enter the Fermi distribution are identical to those entering in the wave-packet equations of motion~\cite{liu2022berry,xiao2025proper}. Here, it suffices to retain only the leading term $\tilde \varepsilon_a=\varepsilon_{aB}$.
We expand the distribution function $g$ in powers of the electric field as
$g=f_B+eE_{\nu}e^{st}g^{(1)}_{\nu}+e^2E_{\nu}E_{\gamma} e^{2st}g^{(2)}_{\nu\gamma}+\dots$, substitute this expansion into  Eq.~(\ref{f2}), and use Eq.~(\ref{f1}) to obtain the following hierarchy of equations
\begin{eqnarray}\label{f3}
(R_1^{-1}-eB_\rho\mathcal L_\rho)g^{(1)}_{\nu}
&=&(\partial_\nu+eB_\rho\mathcal P_{\nu\rho})f_B,\nonumber\\
(R_2^{-1}-eB_\rho\mathcal L_\rho)g^{(2)}_{\nu\gamma}
&=&\operatorname{Sym}_{\nu\gamma}
\left[(\partial_\nu+eB_\rho\mathcal P_{\nu\rho})g^{(1)}_{\gamma}\right].
\end{eqnarray}
Here, $R_n=(\tau^{-1}_{tr}+ns)^{-1}$  and $\mathcal P_{\nu\rho}=(\delta_{\nu\rho}\Omega_{a\mu}-\delta_{\mu\nu}\Omega_{a\rho})\partial_\mu$. We 
further expand $g^{(i)}$ in terms of magnetic field as $g^{(i)}=g^{(i,0)}+eB_\rho g^{(i,B)}_{\rho}+\dots$, and substitute this expansion into Eq.~(\ref{f3}) to obtain
\begin{eqnarray}\label{f4}
g^{(1,0)}_{\nu}&=&R_1\partial_\nu f_a,~~
g^{(2,0)}_{\nu\gamma}=R_1R_2\partial_\nu \partial_\gamma f_a,\nonumber\\
g^{(1,B)}_{\nu\rho}&=&R_1\left[\mathcal P_{\nu\rho}f_a-\partial_\nu(M_{a\rho} f_a')\right]
+R_1^2\mathcal L_\rho\partial_\nu f_a,\nonumber\\
g^{(2,B)}_{\nu\gamma\rho}
&=&\operatorname{Sym}_{\nu\gamma}\Big\{
R_1R_2\Big[
\partial_\nu(\mathcal P_{\gamma\rho}f_a)
+\mathcal P_{\nu\rho}\partial_\gamma f_a
-\partial_\nu\partial_\gamma(M_{a\rho} f_a')
\Big]\nonumber\\&&+R_1^2R_2\partial_\nu\left(\mathcal L_\rho\partial_\gamma f_a\right)
+R_1R_2^2\mathcal L_\rho(\partial_\nu\partial_\gamma f_a)
\Big\}.
\end{eqnarray}
Up to the first-order in magnetic field, 
the term $D_{\mathrm{eff}}\dot r_\mu$ is $v_\mu+eB_\rho J_{\mu\rho}+eE_\nu e^{st} F^a_{\mu\nu}$, where $J_{\mu\rho}
=\delta_{\mu\rho}W_a-\partial_\mu M_{a\rho}$. Substituting this relation and Eq.~(\ref{f4}) into the current expression, we obtain the conductivity describing the nonreciprocal static magnetotransport as
\begin{eqnarray}\label{f5}
\sigma_{\mu\nu\gamma\rho}
=-\frac{e^4}{V}\sum_{\mathbf{k},a}
\bigg[v_\mu g^{(2,B)}_{\nu\gamma\rho}
+J_{\mu\rho}g^{(2,0)}_{\nu\gamma}
+\operatorname{Sym}_{\nu\gamma}
\left(F^a_{\mu\nu}g^{(1,B)}_{\gamma\rho}\right)\bigg].
\end{eqnarray}

\begin{figure}
\centering
\includegraphics[width=0.5
\textwidth]{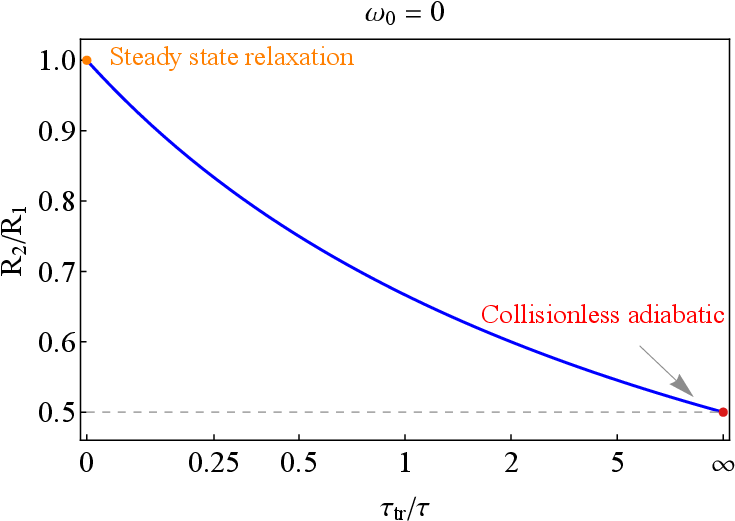}
\caption{Schematic of the ratio $R_2/R_1$ in the dc limit. 
}\label{figure.3}
\end{figure}

The terms with three
 $R_n$ are
 \begin{eqnarray}\label{f6}
\sigma^{(3)}_{\mu\nu\gamma\rho}
&=&-\frac{e^4}{V}\sum_{\mathbf{k},a}
\operatorname{Sym}_{\nu\gamma}v_\mu\big[R^2_1R_2\partial_\nu (\mathcal L_\rho\partial_\gamma f_a) +R_1R^2_2\mathcal L_\rho
       (\partial_\nu\partial_\gamma f_a)\big]\nonumber\\
       &=&\frac{e^4R_1R_2}{V}
\epsilon_{\delta\eta\rho}
\sum_{\mathbf k,a}\partial_\eta f_a
\operatorname{Sym}_{\nu\gamma}
\big[
R_2v_{a\mu}\partial_\nu\partial_\gamma v_{a\delta}
+(R_1+2R_2)
\partial_\mu v_{a\nu}\partial_\gamma v_{a\delta}
\big].
\end{eqnarray}
In the derivation, we have used the property \(\mathcal L_\rho f_a=0\). The adiabatic switch-on prescription corresponds to the collisionless limit of the Boltzmann equation with $1/\tau_{tr}=0$, which yields $R_1=\tau$ and $R_2=\tau/2$ in the dc limit (see  Fig.~\ref{figure.3}). In this case, the above result in Eq.~(\ref{f6}) reduces to Eq.~(\ref{d7}). For the conventional steady state relaxation time approximation, one sets $1/\tau=0$, which gives $R_1=R_2=\tau_{tr}$  in the same limit. Under this approximation, we obtain
\begin{eqnarray}\label{f6-1}
\sigma^{(3)}_{\mu\nu\gamma\rho}
       &=&\frac{\tau^3_{tr}e^4}{V}
\epsilon_{\delta\eta\rho}
\sum_{\mathbf k,a}\partial_\eta f_a
\operatorname{Sym}_{\nu\gamma}
\big(
v_{a\mu}\partial_\nu\partial_\gamma v_{a\delta}
+
3\partial_\mu v_{a\nu}\partial_\gamma v_{a\delta}
\big).
\end{eqnarray}
Eq.~(\ref{f6-1}) is consistent with the result reported in Ref.~\cite{Tazai2025}. For a two-dimensional system under a perpendicular magnetic field, it can also be recovered from the second-harmonic distribution function in Eq. (C4) of Ref.~\cite{PhysRevB.105.045421} through integrating by parts over the Brillouin zone.

The terms with two $R_n$ in the conductivity are
 \begin{eqnarray}\label{f7}
\sigma^{(2)}_{\mu\nu\gamma\rho}
&=&-\frac{e^4}{V}\sum_{\mathbf{k},a}
\operatorname{Sym}_{\nu\gamma}\bigg\{R_1R_2\Big[
v_\mu\partial_\nu(\mathcal P_{\gamma\rho}f_a)
+v_\mu\mathcal P_{\nu\rho}\partial_\gamma f_a
\nonumber\\&&-v_\mu\partial_\nu\partial_\gamma(M_{a\rho} f_a')
+J_{\mu\rho}\partial_\nu\partial_\gamma f_a\Big]
+R_1^2F^a_{\mu\nu}\mathcal L_\rho\partial_\gamma f_a\bigg\}\nonumber\\
&=&
\frac{e^4R_1R_2}{V}
\sum_{\mathbf k,a}
 f^{'}_a
\operatorname{Sym}_{\nu\gamma}
\bigg[
M_{a\rho}\partial_\nu\partial_\gamma v_{a\mu} +\delta_{\nu\rho}\Omega_{a\xi}\partial_{\mu}(v_{a\xi}v_{a\gamma})\nonumber\\&&+v_{a\gamma}\big(\delta_{\mu\rho}\partial_{\nu}W_a-\partial_{\mu}\partial_{\nu}M_{a\rho}-2\Omega_{a\rho}\partial_{\nu}v_{a\mu}-v_{a\mu}\partial_{\nu}\Omega_{a\rho}+\frac{R_1}{R_2}\mathcal {L_\rho} F^a_{\mu\nu}\big)
\bigg].
\end{eqnarray}
The identity $\partial_\mu\Omega_{a\mu}=0$ is used. In the collisionless adiabatic switch-on case,  
the above result reproduces Eq.~(\ref{d10}), while in the conventional
steady state relaxation time case, it becomes
 \begin{eqnarray}\label{f7-1}
\sigma^{(2)}_{\mu\nu\gamma\rho}
&=&
\frac{\tau^2_{tr}e^4}{V}
\sum_{\mathbf k,a}
 f^{'}_a
\operatorname{Sym}_{\nu\gamma}
\bigg[
M_{a\rho}\partial_\nu\partial_\gamma v_{a\mu} +\delta_{\nu\rho}\Omega_{a\xi}\partial_{\mu}(v_{a\xi}v_{a\gamma})\nonumber\\&&+v_{a\gamma}\big(\delta_{\mu\rho}\partial_{\nu}W_a-\partial_{\mu}\partial_{\nu}M_{a\rho}-2\Omega_{a\rho}\partial_{\nu}v_{a\mu}-v_{a\mu}\partial_{\nu}\Omega_{a\rho}+\mathcal {L_\rho} F^a_{\mu\nu}\big)
\bigg].
\end{eqnarray}
The Berry curvature terms in Eq.~(\ref{f7-1}) follow from Eq.~(A4) of Ref.~\cite{liu2025intrinsic} after integration by parts over the Brillouin zone. The orbital moment terms follow from expanding the equilibrium distribution and the band velocity in Eq.~(A5) of that reference to first order in the magnetic field, with the band energy taken as \(\widetilde{\varepsilon}_a=\varepsilon_a-eB_\rho M_{a\rho}\).  We also note that the final term in their published Eq.~(15) has the opposite sign to our result.
 For a two-dimensional system subject to a perpendicular magnetic field, i.e., with $\delta_{\nu z}=0$ and $W_a=0$,  Eq.~(\ref{f7-1}) recovers the sum of the orbital moment, anomalous velocity Lorentz force, and phase space contributions given in Eqs.~(11)–(13) of Ref.~\cite{PhysRevB.105.045421}.  Ref.~\cite{PhysRevB.109.085202} computed the conductivity $\sigma_{xxxz}$ using a Landau-level basis.  Both approaches yield a vanishing response when the $xz$ mirror symmetry is preserved.
 Ref.~\cite{morimoto2016semiclassical} also derived a magnetic field linear second-harmonic current. However, for configurations with current and electric field along direction s and magnetic field along direction \(\rho\) (\(\rho\perp s\)), our result contains an additional contribution proportional to \(\sum_{\mathbf k,a}f'_a v_{as}^{2}\partial_s\Omega_{a\rho}\) compared with the dc limit of their Eq.~(64).

To derive the contribution linear in  relaxation time, we need to consider the electric and magnetic induced central position shifts of the wave packet. To leading order, the electric shift is  $A_{ai}^E=eE_\nu e^{st} (\mathcal{G}^a_{i\nu}-s\bar F^a_{i\nu})$, while the static magnetic field gives $A_{ai}^B=eB_\rho  {\Lambda}_{i\rho}$ for two-band system~\cite{PhysRevLett.112.166601}.
Consequently, the first order correction to the Berry curvature is ${\Omega}^{(1)}_{a\rho}=\big(\nabla_\mathbf {k} \times\mathbf{A}_a^E\big)_\rho+ \big(\nabla_\mathbf {k} \times\mathbf{A}_a^B\big)_\rho$, and  the energy correction for the wave packet reads $\tilde\varepsilon^{(2)}_a=-\frac{1}{2}e E_\nu e^{st} A^E_{a\nu}+e B_\rho \big(\mathbf v\times\mathbf A_a^E\big)_\rho$~\cite{PhysRevB.103.045401,PhysRevB.110.245406}.
The energy shift  entering the Fermi distribution is now $\tilde \varepsilon_a=\varepsilon_{aB}+\tilde \varepsilon^{(2)}_a$.
The electric field induced shift also modifies the phase space
factor
$D_{\mathrm{eff}}
=1+e\mathbf B\cdot\boldsymbol\Omega_a
  +e\mathbf B\cdot \big(\nabla_{\mathbf k}\times\mathbf A_a^E\big)
  +O(E^2B,B^2)$.
Because \(\mathbf A_a^{E}\) already carries one power of the electric field, this correction is of order $EB$. The magnetic field induced curvature \(\nabla_{\mathbf k}\times\mathbf A_a^{B}\), by contrast, enters the same factor only at order \(B^2\).
Using the equations of
motion $\mathbf {\dot r}=\nabla_\mathbf {k} \big(\tilde{\varepsilon}_a+\tilde{\varepsilon}^{(2)}_a\big)+\partial_t \mathbf{A}_a^E-\mathbf {\dot k}\times \big(\mathbf{\Omega}_a+\mathbf{\Omega}^{(1)}_a\big)$~\cite{PhysRevB.110.245406} and 
$\mathbf {\dot k}=-e(\mathbf{E}+\mathbf {\dot r}\times\mathbf B)$, we obtain the following correction to the phase space weighted velocity \(D_{\mathrm{eff}}\dot r_\mu\), with both factors expanded consistently:
 \begin{eqnarray}\label{f8}
\delta\big(D_{\mathrm{eff}}\dot r_\mu\big)^{(1)}
&=&
seE_\nu e^{st}\mathcal G^a_{\mu\nu}+e^2 E_\nu B_\rho e^{st}J_{\mu;\nu\rho}
+e^2 E_\nu E_\gamma e^{2st}J^{EE}_{\mu;\nu\gamma},
\end{eqnarray}
where $J_{\mu;\nu\rho}
=\partial_\mu (\epsilon_{ij\rho}v_i\mathcal G^a_{j\nu})
 +\partial_\mu\Lambda_{\nu\rho}-\partial_\nu\Lambda_{\mu\rho}
 +\delta_{\mu\rho}v_i (\epsilon_{ijl}\partial_j\mathcal G^a_{l\nu})$ and $J^{EE}_{\mu;\nu\gamma}
=\frac12\partial_\mu \mathcal G^a_{\nu\gamma}
 -\operatorname{Sym}_{\nu\gamma}\partial_\nu \mathcal G^a_{\mu\gamma}$. In addition, the distribution function receives corrections
 \begin{eqnarray}\label{f9}
\delta\Big[g^{(2,0)}_{\nu\gamma}\Big]^{(1)}
&=&-\frac{ R_2}{2\tau_{tr}}f'_a\mathcal G^a_{\nu\gamma},~~
\delta \Big[g^{(1,B)}_{\nu\rho}\Big]^{(1)}=\epsilon_{ij\rho}\mathcal G^a_{j\nu}\partial_i f_a,\nonumber\\
\delta \Big[g^{(2,B)}_{\nu\gamma\rho}\Big]^{(1)}
&=&\operatorname{Sym}_{\nu\gamma}\Big[
 R_2N_{\nu\gamma\rho}
f_a
+R_2
\partial_\nu(\epsilon_{ij\rho}\mathcal  G^a_{j\gamma}\partial_if_a)
+sR_1R_2\epsilon_{ij\rho}\mathcal G^a_{j\nu}\partial_i\partial_\gamma f_a
\Big]-\frac{R^2_2}{2\tau_{tr}}\mathcal{L}_\rho (f'_a\mathcal G^a_{\nu\gamma}),\nonumber\\
\end{eqnarray}
 where $N_{\nu\gamma\rho}
=\big(-\frac12\epsilon_{ij\rho}\partial_j\mathcal G^a_{\nu\gamma}
+\delta_{\gamma\rho}\epsilon_{ijl}\partial_j\mathcal G^a_{l\nu}
-\delta_{i\gamma}\epsilon_{\rho jl}\partial_j\mathcal G^a_{l\nu}
\big)\partial_i$. Combining Eq.~(\ref{f8}) with Eqs.~(\ref{f9}), we arrive at 
\begin{eqnarray}\label{f11}
\sigma^{(1)}_{\mu\nu\gamma\rho}
&=&-\frac{e^4}{V}\sum_{\mathbf k,a}
\operatorname{Sym}_{\nu\gamma}\Big\{
v_{a\mu}\Big[
 R_2 N_{\nu\gamma\rho}f_a
 +R_2
\partial_\nu(\epsilon_{ij\rho}\mathcal G^a_{j\gamma}\partial_i f_a)
     +sR_1R_2\epsilon_{ij\rho}\mathcal G^a_{j\nu}\partial_i\partial_\gamma f_a\nonumber\\&&-\frac{R^2_2}{2\tau_{tr}}\mathcal L_\rho(f'_a\mathcal G^a_{\nu\gamma})
 \Big]+R_1F^a_{\mu\nu}
 \Big[\mathcal P_{\gamma\rho}f_a
-\partial_\gamma(M_{a\rho}f'_a)\Big]+sR_1^2\mathcal G^a_{\mu\nu}
\mathcal L_\rho\partial_\gamma f_a+R_1J^a_{\mu;\nu\rho}\partial_\gamma f_a
\Big\},\nonumber\\
&=&\frac{e^4}{V}\sum_{\mathbf k,a}
\operatorname{Sym}_{\nu\gamma}\Big\{
\epsilon_{\delta j\rho}\partial_\delta f_a
\Big[
 R_1 F^a_{\mu\nu}F^a_{\gamma j}
 +(R_1+sR_1^2)\mathcal G^a_{\mu\gamma}\partial_jv_{a\nu}
 +\frac{R_2}{2} \big(1+\frac{R_2}{\tau_{tr}} \big)\mathcal G^a_{\nu\gamma}\partial_jv_{a\mu}\Big]\nonumber\\&&
+R_1(\partial_\nu f_a)
 \big(\partial_\gamma\Lambda^a_{\mu\rho}
     -\partial_\mu\Lambda^a_{\gamma\rho}\big)
-R_1 f'_a M_{a\rho}\,\partial_\gamma F^a_{\mu\nu}
\Big\}.
\end{eqnarray}
Under collisionless adiabatic switching,  this equation reproduces Eq.~(\ref{d11}), and in the conventional
steady state  relaxation time prescription, we have
\begin{eqnarray}\label{f11-1}
\sigma^{(1)}_{\mu\nu\gamma\rho}
&=&\frac{\tau_{tr} e^4}{V}\sum_{\mathbf k,a}
\operatorname{Sym}_{\nu\gamma}\Big\{
\epsilon_{\delta j\rho}\partial_\delta f_a
\Big[
 F^a_{\mu\nu}F^a_{\gamma j}
 +\mathcal G^a_{\mu\gamma}\partial_jv_{a\nu}
 + \mathcal G^a_{\nu\gamma}\partial_jv_{a\mu}\Big]\nonumber\\&&
+(\partial_\nu f_a)
 \big(\partial_\gamma\Lambda^a_{\mu\rho}
     -\partial_\mu\Lambda^a_{\gamma\rho}\big)
- f'_a M_{a\rho}\,\partial_\gamma F^a_{\mu\nu}
\Big\},
\end{eqnarray}
with Ohmic part
\begin{eqnarray}\label{f11-2}
\sigma^{(1,O)}_{\mu\nu\gamma\rho}
&=&
\frac{2\tau_{\rm tr}e^4}{V}
\sum_{\mathbf k,a}
\epsilon_{\delta j\rho}\partial_\delta f_a
\operatorname{Sym}_{\mu\nu\gamma}
(\mathcal G^a_{\nu\gamma}\partial_j v_{a\mu}).
\end{eqnarray}
For a two-dimensional system in a perpendicular magnetic field, the Berry curvature product and orbital  moment terms in Eq.~(\ref{f11-1}) reproduce Eq. (C7) of Ref.~\cite{PhysRevB.105.045421} except for the normalized quantum metric and magnetic field induced shift terms, which are retained in Eq.~(\ref{f11-1}) but absent in that reference. The Berry curvature product alone also reproduces the Hall current derived in Ref.~\cite{PhysRevB.103.045105} for Weyl semimetals, as well as the conductivity tensor of Eq. (5) in Ref.~\cite{PhysRevB.110.115123}. The curl of the magnetic field induced positional shift exhibits the same tensor structure as Eq. (27) of Ref.~\cite{PhysRevResearch.5.043156}.

To investigate the intrinsic contribution, we consider the second-order correction, induced by the electric and magnetic fields, to the central position shift of the wave packet, given by $A^{EE}_{ai}=e^2E_\nu E_\gamma e^{2st} \big(-3\bar T^a_{i\nu\gamma}+\frac{1}{2}\operatorname{Sym}_{\nu\gamma}\partial_
{\nu}\bar F^a_{i\gamma}\big)$~\cite{PhysRevB.107.075411,PhysRevB.110.195131}, and $A^{EB}_{ai}=e^2E_\nu B_\rho e^{st} \big(\mathcal{K}^a_{i\nu\rho}+
\frac{1}{2}\mathcal{L}_\rho\bar F^a_{i\nu}\big)$,  where the derivation is given in Appendix A.
The corresponding second-order correction to the Berry curvature reads ${\Omega}^{(2)}_{a\rho}=\big(\nabla_\mathbf {k} \times\mathbf{A}_a^{EE}\big)_\rho+ \big(\nabla_\mathbf {k} \times\mathbf{A}_a^{EB}\big)_\rho$. Keeping only the term that is quadratic in the electric field and linear in the magnetic field, we obtain the  energy correction  $\tilde\varepsilon^{(3)}_a=e^3E_\nu E_\gamma B_\rho e^{2st}\bigg[\epsilon_{ij\rho}v_{ai}
\left(-3\bar T^a_{j\nu\gamma}
+\tfrac12\operatorname{Sym}_{\nu\gamma}
                  \partial_\nu\bar F^a_{j\gamma}\right)
-\tfrac12\mathcal K^a_{\nu\gamma\rho}
+\tfrac12\Omega_{a\rho}\mathcal G^a_{\nu\gamma}\bigg]$, see Appendix~B.
Now the energy  entering the Fermi distribution contains three terms  \(\tilde\varepsilon_a=\varepsilon_{aB}+\tilde\varepsilon^{(2)}_a+\tilde\varepsilon^{(3)}_a\), and the Taylor expansion of the Fermi distribution gives, beyond first order, the second-order term  $\frac{1}{2}e^2 E_\nu e^{st} A^E_{a\nu}B_\rho M_{a\rho}f''_a$. 
For the intrinsic response of order \(E^2B\), the phase space volume
factor must also incorporate the curvature generated by the second-order electric positional shift
$\nabla_{\mathbf k}\times\mathbf A_a^{EE}$.
To first order in \(\mathbf B\) and through second order in
\(\mathbf E\), the factor takes the form
$D_{\mathrm{eff}}
=1+e\mathbf B\cdot
 \bigl(\boldsymbol\Omega_a
       +\nabla_{\mathbf k}\times\mathbf A_a^E
       +\nabla_{\mathbf k}\times\mathbf A_a^{EE}\bigr)
 +O(E^3B,B^2)$.
Expanding \(D_{\mathrm{eff}}\dot r_\mu\) to the required orders
in the fields, we obtain 
 \begin{eqnarray}\label{f12}
\delta\big(D_{\mathrm{eff}}\dot r_\mu\big)^{(2)}
&=&-s^2eE_\nu e^{st}\bar F^a_{\mu\nu}+se^2E_\nu E_\gamma e^{2st}\big(-6\bar T^a_{\mu\nu\gamma}
 +2\operatorname{Sym}_{\nu\gamma}\partial_\nu\bar F^a_{\mu\gamma}\big)\nonumber\\&&
 +se^2 E_\nu  B_\rho e^{st}J^{EB}_{\mu;\nu\rho}+e^3E_\nu E_\gamma B_\rho e^{2st}  J^{EEB}_{\mu;\nu\gamma\rho},
\end{eqnarray}
where $J^{EB}_{\mu;\nu\rho}
=
\mathcal K^a_{\mu\nu\rho}
+\frac{3}{2}\mathcal L_\rho\bar F^a_{\mu\nu}
-\epsilon_{ij\rho}\,\partial_i
\left(v_{a\mu}\bar F^a_{j\nu}\right)$, and $J^{EEB}_{\mu;\nu\gamma\rho}
=\operatorname{Sym}_{\nu\gamma}\bigg\{
\partial_\mu\Big[
 \epsilon_{ij\rho}v_{ai}
 \left(-3\bar T^a_{j\nu\gamma}
       +\frac{1}{2}\partial_\nu\bar F^a_{j\gamma}\right)
 +\tfrac{1}{2}\mathcal K^a_{\nu\gamma\rho}
 +\frac{1}{2}\Omega_{a\rho}\mathcal G^a_{\nu\gamma}
 \Big]-\partial_\nu\left(
     \mathcal K^a_{\mu\gamma\rho}
     +\frac{1}{2}\mathcal L_\rho\bar F^a_{\mu\gamma}
     \right)+\delta_{\mu\rho}\Big[
 v_{ai}\epsilon_{ijl}\partial_j
 \left(-3\bar T^a_{l\nu\gamma}
       +\frac{1}{2}\partial_\nu\bar F^a_{l\gamma}\right)
 -\tfrac{1}{2}\Omega_{ai}\partial_i\mathcal G^a_{\nu\gamma}
 \Big]\bigg\}$.
In addition, we have the second-order correction to the distribution function 
\begin{eqnarray}\label{f13}
\delta \Big[g^{(1,B)}_{\nu\rho}\Big]^{(2)}&=&-s\epsilon_{ij\rho}\bar F^a_{j\nu}\partial_i f_a,\nonumber\\
\delta \Big[g^{(2,B)}_{\nu\gamma\rho}\Big]^{(2)}
&=&\operatorname{Sym}_{\nu\gamma}\Big[
 sR_2N^{(2)}_{\nu\gamma\rho}f_a
-sR_2
\partial_\nu\left(\epsilon_{ij\rho}\bar F^a_{j\gamma}\partial_i f_a\right)
-s^2R_1R_2\epsilon_{ij\rho}\bar F^a_{j\nu}\partial_i\partial_\gamma f_a
\Big]\nonumber\\&&+\frac{R_2}{\tau_{tr}}\big(f'_aZ_{\nu\gamma\rho}+\frac{1}{2}f^{''}_aM_{a\rho}\mathcal{G}^a_{\nu\gamma}\big),
\end{eqnarray}
where $N^{(2)}_{\nu\gamma\rho}
=
\left[
\epsilon_{ij\rho}
 \left(-6\bar T^a_{j\nu\gamma}+\partial_\nu\bar F^a_{j\gamma}\right)
-\delta_{\gamma\rho}\epsilon_{ijl}\partial_j\bar F^a_{l\nu}
+\delta_{i\gamma}\epsilon_{\rho jl}\partial_j\bar F^a_{l\nu}
\right]\partial_i$ and $Z_{\nu\gamma\rho}=\epsilon_{ij\rho}v_{ai}
\left(-3\bar T^a_{j\nu\gamma}
+\tfrac12\operatorname{Sym}_{\nu\gamma}
                  \partial_\nu\bar F^a_{j\gamma}\right)
-\tfrac12\mathcal K^a_{\nu\gamma\rho}
+\tfrac12\Omega_{a\rho}\mathcal G^a_{\nu\gamma}$.
Consequently, the intrinsic contribution takes the form
\begin{eqnarray}\label{f14}
\sigma^{(0)}_{\mu\nu\gamma\rho}
&=&-\frac{e^4}{V}\sum_{\mathbf k,a}
\operatorname{Sym}_{\nu\gamma}\Big\{
v_{a\mu}\delta \Big[g^{(2,B)}_{\nu\gamma\rho}\Big]^{(2)}+\epsilon_{ij\rho}
 F^a_{\mu\nu}\mathcal G^a_{j\gamma}\partial_i f_a+sR_1\mathcal G^a_{\mu\nu}
 \left[\mathcal P_{\gamma\rho}f_a
    -\partial_\gamma\left(M_{a\rho}f'_a\right)\right]\nonumber\\&&-\frac{R_2}{2\tau_{tr}}(\delta_{\mu\rho}W_a-\partial_\mu M_{a\rho})f'_a\mathcal{G}^a_{\nu\gamma} -s^2R_1^2\bar F^a_{\mu\nu}
        \mathcal L_\rho\partial_\gamma f_a+sR_1 J^{EB}_{\mu;\nu\rho}\partial_\gamma f_a
 -M_{a\rho}f'_a J^{EE}_{\mu;\nu\gamma}
 +f_aJ^{EEB}_{\mu;\nu\gamma\rho}
\Big\}\nonumber\\
&=&\frac{R_2 e^4}{R_1 V}\sum_{\mathbf k,a} f'_a
\operatorname{Sym}_{\nu\gamma}
\Big(1-\frac{R^2_1}{R^2_2}\mathsf P_{\mu\nu}\Big)
\Big[
v_{a\mu}\mathcal K^a_{\nu\gamma\rho}
+\big(M_{a\rho}\partial_\mu+\delta_{\mu\rho}W_a
-v_{a\mu}\Omega_{a\rho}\big)\mathcal G^a_{\nu\gamma}\nonumber\\&& +\Big(\frac{R_1}{R_2}-\frac{1}{2}\Big)
       v_{a\mu}\mathcal L_\rho\bar F^a_{\nu\gamma}\Big].
\end{eqnarray}
In the collisionless adiabatic case, this expression reduces to Eq.~(\ref {d12}), while in the constant relaxation time case, it takes the form
\begin{eqnarray}\label{f15}
\sigma^{(0)}_{\mu\nu\gamma\rho}&=&
\frac{ e^4}{ V}\sum_{\mathbf k,a} f'_a
\operatorname{Sym}_{\nu\gamma}
\Big(1-\mathsf P_{\mu\nu}\Big)
\Big[
v_{a\mu}\mathcal K^a_{\nu\gamma\rho}
+\big(M_{a\rho}\partial_\mu+\delta_{\mu\rho}W_a
-v_{a\mu}\Omega_{a\rho}\big)\mathcal G^a_{\nu\gamma}\nonumber\\&& +\frac{1}{2}v_{a\mu}\mathcal L_\rho\bar F^a_{\nu\gamma}\Big].
\end{eqnarray}
With the magnetic-field index fixed, the identity $\operatorname{Sym}_{\mu\nu\gamma}
\operatorname{Sym}_{\nu\gamma}(1-P_{\mu\nu})
=\operatorname{Sym}_{\mu\nu\gamma}(1-P_{\mu\nu})=0$ ensures that its Ohmic term vanishes, leaving only a purely Hall response for the steady state dc limit.
%\begin{eqnarray}\label{f16}
%\sigma^{(0,O)}_{\mu\nu\gamma\rho}
%&=&\frac{e^4}{2V}\sum_{\mathbf k,a} f'_a
 %\operatorname{Sym}_{\mu\nu\gamma}
%\Big\{
%-v_{a\mu}\mathcal K^a_{\nu\gamma\rho}
%-M_{a\rho}\partial_\mu\mathcal G^a_{\nu\gamma}
%\nonumber\\&&+\epsilon_{ij\rho}v_{ai}
%\Big[
%F^a_{\mu j}\mathcal G^a_{\nu\gamma}
%+v_{a\mu}\big(
%\partial_\nu\bar F^a_{j\gamma}-6\bar T^a_{j\nu\gamma}
%\big)
%\Big]\Big\},\nonumber\\
%\sigma^{(0,H)}_{\mu\nu\gamma\rho}
%&=&\frac{e^4}{2V}\sum_{\mathbf k,a} f'_a
%(\operatorname{Sym}_{\nu\gamma}-\operatorname{Sym}_{\mu\nu\gamma})\Big\{
%2v_{a\mu}\mathcal K^a_{\nu\gamma\rho}
%+2M_{a\rho}\partial_\mu\mathcal %G^a_{\nu\gamma}
%\nonumber\\&&+\epsilon_{ij\rho}v_{ai}
%\Big[
%F^a_{\mu j}\mathcal G^a_{\nu\gamma}
%+v_{a\nu}\partial_j\bar F^a_{\mu\gamma}
%+v_{a\mu}\big(
%\partial_\nu\bar F^a_{j\gamma}-6\bar T^a_{j\nu\gamma}
%\big)
%\Big]\Big\}.
%\end{eqnarray}
In a strictly two-dimensional system with minimal orbital coupling, this Hall response requires a magnetic field perpendicular to the plane.
This differs from the intrinsic nonlinear planar Hall magnetotransport reported so far~\cite{PhysRevLett.130.126303,PhysRevB.108.075155,PhysRevB.111.075145,qdvf-q7w9}, which has been formulated exclusively for in-plane fields. In that configuration, by contrast, our intrinsic contribution vanishes.

 It can be seen that  the collisionless switch-on prescription and the conventional steady state relaxation time approximation involve taking the limits in a different order, and this difference changes the relative weights of the geometric terms in the response.
 However, under the same adiabatic switch-on prescription, the Boltzmann approach reproduces the results of the Green's function treatment.
The Green's function approach treats interband coherence and the coupling to the orbital magnetic field explicitly, making it a benchmark for the clean  response. Extending the corresponding calculation to dirty transport requires a scattering model that treats the self-energy and the  vertex corrections consistently, which is beyond the scope of this paper.

\section{Example}

We next apply the two intrinsic conductivities obtained above for a static magnetic field, Eqs.~(\ref{d12}), and (\ref{f15}),
to the 
%linear Dirac model considered above has \(\bar T^{a}_{\mu\nu\gamma}=0\). To isolate the response governed by this tensor, we consider a 
two-dimensional array of chains oriented along $x$. In a fixed basis of two orbitals centered at the same site, the Bloch Hamiltonian reads
\begin{eqnarray}\label{a68}
H(\mathbf k)=-2t_y\cos k_y\sigma_0
+\alpha\cos k_x\,\sigma_x+\beta\sin k_x\sigma_y+m\sigma_z,
\end{eqnarray}
where the lattice spacing is set to unity. The model is invariant under time-reversal, and both orbitals have the same parity under \(y\mapsto-y\). Under this reflection, current along the chains \(j_x\) and \(E_x\) are even, whereas \(j_y\), \(E_y\), and \(B_z\) are odd. At order \(E^2B_z\) the longitudinal current is therefore proportional to \(E_xE_yB_z\), while a drive along $x$ alone suffices to generate a transverse current proportional to \(E_x^2B_z\), since \(E_x^2B_z\) is odd under the reflection and \(j_y\) likewise.

Because the transverse hopping is identical for the two orbitals, both bands acquire the same velocity \(v_{ay}=2t_y\sin k_y\), while their projectors remain independent of \(k_y\). It follows that \(F^{a}_{xy}=\Omega_{az}=M_{az}=0\) throughout the Brillouin zone. The integrands of the conventional $\tau^2$ conductivity in Eq.~(\ref{d10}) and  $\tau^2_{tr}$ conductivity in Eq.~(\ref{f7-1}) thus vanish  in the collisionless adiabatic and steady dc limits, respectively. Terms odd in the respective time scale cancel since they are forbidden by time-reversal symmetry.

For a two-band Hamiltonian, the quantum geometric quantities follow from the formulas in Appendix~C.
With \(d^2=m^2+\alpha^2\cos^2 k_x+\beta^2\sin^2 k_x\),  we have 
%Eqs.~(\ref{ss11}) and (\ref{fin}) give
\begin{eqnarray}
\bar T^a_{xxx}=\frac{a m\alpha\beta}{16d^5},
\qquad
\mathcal K^a_{xxz}=-6v_{ay}\bar T^a_{xxx},
\end{eqnarray}
where $a=\pm1$. Every component of \(\bar T^{a}\) carrying a $y$ index vanishes, so the intrinsic conductivities reduce to a single Fermi-surface integral,
\begin{eqnarray}
C=\frac{e^4}{V}\sum_{\mathbf k,a} f'_a v_{ay}^{2}\bar T^a_{xxx}.
\end{eqnarray}
At zero temperature, when the Fermi level crosses a single band, \(\bar T^{a}_{xxx}\) has a definite sign for \(m,\alpha,\beta\neq0\). The Fermi-surface integral is therefore finite whenever \(v_{ay}\) is nonzero over a finite portion of that surface. Substitution into Eqs.~(\ref{d12}) and (\ref{f15}) yields
\begin{eqnarray}\label{fff}
\bigl(\sigma^{(0)}_{xxyz},\sigma^{(0)}_{yxxz}\bigr)_{\rm ad}
  &=&(6C,-3C),\nonumber\\
\bigl(\sigma^{(0)}_{xxyz},\sigma^{(0)}_{yxxz}\bigr)_{\rm st}
  &=&(3C,-6C).
\end{eqnarray}
All other independent in-plane components vanish  upon momentum integration. The coefficients \(\sigma^{(0)}_{ijk\ell}\) in the steady state satisfy $2\sigma^{(0)}_{xxyz}+\sigma^{(0)}_{yxxz}=0$, a constraint that follows from the Hall symmetry embodied in Eq.~(\ref{f15}).

\begin{figure}
\centering
\includegraphics[width=0.5\textwidth]{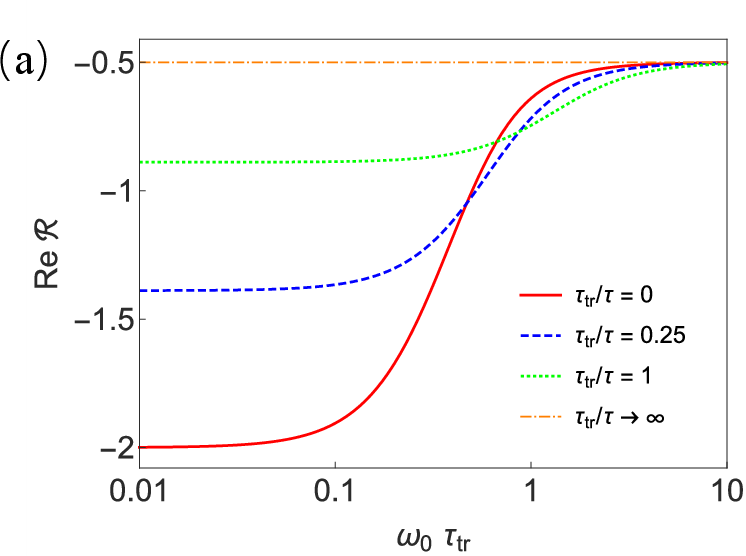}\hfill
\includegraphics[width=0.5\textwidth]{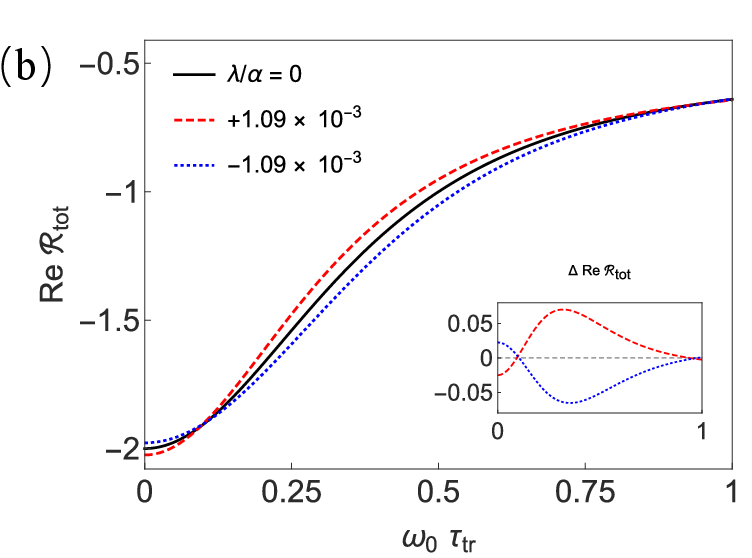}
\caption{Second-harmonic magnetotransport in the two-orbital chain array.
(a) Real part of the intrinsic conductivity ratio
$\mathcal{R}$ versus
$\omega_0\tau_{\rm tr}$.  The horizontal line gives the collisionless
value at fixed $\omega_0\tau_{\rm tr}$.
(b) Real part of the total ratio  \(\mathcal R_{\mathrm{tot}}\) for equal and unequal transverse hopping.  The
inset shows the deviation from the equal hopping curve.  Parameters in  (b): $(\beta,m,t_y,\mu,k_{\rm B}T)/\alpha=(0.7,0.8,0.15,1.18,0.01)$, \(u_{\mathrm{st}}=10\), and \(\tau^{-1}=0\). 
}\label{figure.6}
\end{figure}

The two components can be measured using a static field \(B_z\). Let \(j^{\mathrm{odd}}_{\mu}(\theta)\) denote the part of the second-harmonic current that is odd in \(B_z\), for a linearly polarized drive of positive-frequency amplitude \(E\) at angle \(\theta\) to the chains. To leading order in the fields,
\begin{eqnarray}\label{ff72}
\sigma_{xxyz}
=\frac{j_x^{\rm odd}(+45^\circ)-j_x^{\rm odd}(-45^\circ)}
       {2E^2B_z},
\qquad
\sigma_{yxxz}=\frac{j_y^{\rm odd}(0^\circ)}{E^2B_z}.
\end{eqnarray}
%Substituting \(s=0^+-i\omega_0\) and \(\Gamma=1/\tau_{\rm tr}\) into the low-frequency expansion of Eq.~(\ref{f14}) gives 
For this model, Eq.~(\ref{f14}) yields
\begin{eqnarray}
\sigma^{(0)}_{xxyz}
=3C\frac{R_1}{R_2},
\qquad
\sigma^{(0)}_{yxxz}
=-6C\frac{R_2}{R_1}.
\end{eqnarray}
%In the steady dc limit at fixed \(\tau_{\rm tr}\), \(R_1=R_2=\tau_{\rm tr}\). The transverse response then cancels, while the mixed response remains finite at \(3C\). Under collisionless adiabatic switching, \(R_2=R_1/2\), giving \(\sigma^{(0)}_{xxyz}=6C\) and \(\sigma^{(0)}_{yxxz}=-3C\), as stated in Eq.~(\ref{fff}).
The ratio of the two measured conductivities is independent of the common Fermi surface factor \(C\),
\begin{eqnarray}\label{ff74}
\mathcal{R}\equiv\frac{\sigma^{(0)}_{yxxz}}{\sigma^{(0)}_{xxyz}}
=-2\frac{R^2_2}{R^2_1}= -\frac{1}{2}\Big(1+\frac{1}{1+2\tau_{\rm tr}/\tau-2i\omega_0\tau_{\rm tr}}\Big)^2.
\end{eqnarray}
Fig.~\ref{figure.6}~(a) shows how the conductivity ratio varies with drive frequency at fixed \(\tau_{\mathrm{tr}}/\tau\). As \(\omega_0\tau_{\mathrm{tr}}\) increases, \(\operatorname{Re}\mathcal R\) rises monotonically from \(-\tfrac12\left[1+(1+2\tau_{\mathrm{tr}}/\tau)^{-1}\right]^2\) at \(\omega_0\tau_{\mathrm{tr}}\to 0\), asymptotically approaching \(-1/2\) from below.

%At zero drive frequency, \(\mathcal R\) varies monotonically with \(\tau_{\mathrm{tr}}/\tau\), from $-2$ in the steady dc limit (\(\tau_{\mathrm{tr}}/\tau\to0\)) to \(-1/2\) in the collisionless adiabatic limit (\(\tau_{\mathrm{tr}}/\tau\to\infty\)).
%A frequency sweep at fixed finite $\tau_{\rm tr}/\tau$ reveals a distinct feature, see
%Fig.~\ref{figure.6}~(a). As $\omega_0\tau_{\rm tr}$ increases,
%$\operatorname{Re}\mathcal R$ crosses $-\frac{1}{2}$,
%passes through a minimum $-\frac{1}{2}-\frac{1}{16[1+2(\tau_{\rm tr}/\tau)]^2}$ at $\omega_0\tau_{\rm tr}=\frac{\sqrt{3}}{2}[1+2(\tau_{\rm tr}/\tau)]$, and approaches $-1/2$ from below.
%At fixed $\tau_{\rm tr}$, increasing the switch-on rate $1/\tau$
%thus shifts the minimum to higher drive frequency and  reduces its depth.  The minimum provides a quantitative
%test of the harmonic weights without requiring an independent
%determination of $C$. 

A mismatch between the transverse hopping amplitudes limits the suppression of the conventional background. To quantify this effect, we add
$\delta H=\lambda\cos k_y\,\sigma_z$ to Eq.~(\ref{a68}). The perturbation
preserves the reflection $y\mapsto-y$ but makes the band projectors
depend on $k_y$, so that the resulting Berry curvature and orbital magnetic moment are linear in \(\lambda\) to leading order and generate a conventional background in $\sigma_{xxyz}$. For each prescription \(p\in\{\mathrm{ad},\mathrm{st}\}\), we compare this
background with the intrinsic conductivity of the unperturbed model,
\begin{equation}
  \frac{\bigl|\sigma^{(2)}_{xxyz}(\lambda)\bigr|_p}
       {\bigl|\sigma^{(0)}_{xxyz}(0)\bigr|_p}
  \simeq \kappa_p\frac{|\lambda|}{\alpha}u_p^2.
  \label{eq:mismatch-two-limits}
\end{equation}
Here 
$u_{\rm ad}=\alpha\tau/\hbar$ for collisionless adiabatic switching and $u_{\rm st}=\alpha\tau_{\rm tr}/\hbar$ for steady dc transport. For
$(\beta,m,t_y,\mu,k_{\rm B}T)/\alpha=(0.7,0.8,0.15,1.18,0.01)$, Eqs.~(\ref{d10}) and (\ref{d12}) give $\kappa_{\rm ad}=0.335$,
 whereas
Eqs.~(\ref{f7-1}) and (\ref{f15}) give $\kappa_{\rm st}=0.917$.
%Two factors enter this difference. The Lorentz term
%$\mathcal L_z F^a_{\mu\nu}$ has a different relative weight in
%Eqs.~(42) and (53), and the intrinsic reference changes from $3C$
%in the steady dc limit to $6C$ in the adiabatic limit [Eq.~(71)].
At $u_p=10$, the conventional background reaches $10\%$ of the
corresponding intrinsic signal at 
$|\lambda|/\alpha\simeq2.99\times10^{-3}$ in the adiabatic limit and $
1.09\times10^{-3}$ in the steady dc limit, to leading order in the hopping mismatch.

Unequal hopping modify the intrinsic contribution and add a conventional background in either measurement geometry. To quantify how this affects the frequency dependence predicted by Eq.~(\ref{ff74}), we calculate the ratio of the two total conductivities,
\begin{equation}
\mathcal R_{\mathrm{tot}}=
\frac{\sigma^{(0)}_{yxxz}(\lambda)
     +\sigma^{(2)}_{yxxz}(\lambda)}
     {\sigma^{(0)}_{xxyz}(\lambda)
     +\sigma^{(2)}_{xxyz}(\lambda)}.
\end{equation}
For a periodic drive proportional to \(e^{-i\omega_0t}\), we set \(\tau^{-1}=0\) and use \(R_n=(\tau_{\mathrm{tr}}^{-1}-in\omega_0)^{-1}\). We evaluate Eqs.~(\ref{f7}) and (\ref{f14}) for the perturbed Hamiltonian at fixed chemical potential, retaining the \(\lambda\) dependence of the band energies, occupations, and geometric tensors in both channels.

Fig.~\ref{figure.6}~(b)  shows the result at \(u_{\mathrm{st}}=10\). For \(\lambda/\alpha=1.09\times10^{-3}\), at zero drive frequency, the same evaluation gives \(\mathcal R_{\mathrm{tot}}=-2.0250\) for this mismatch and \(-1.9776\) for the opposite sign. All three curves rise monotonically across the plotted range. 
%\(\operatorname{Re}\mathcal R_{\mathrm{tot}}\) reaches \(-0.5625\) at \(\omega_0\tau_{\mathrm{tr}}=\sqrt{3}/2\simeq0.866\). A positive mismatch deepens the minimum to \(-0.5783\) and shifts it to \(0.872\), whereas a negative mismatch raises it to \(-0.5487\) and shifts it to \(0.833\). Thus, at the hopping mismatch corresponding to the \(10\%\) threshold, the frequency of the minimum stays within \(4\%\) of its equal hopping value. This prediction can be tested by measuring  current in the two geometries of Eq.~(\ref{ff72}) and taking the real part of the resulting complex conductivity ratio.  
At \(\omega_0\tau_{\mathrm{tr}}=1/2\), the ratio for equal hopping has \(\operatorname{Re}\mathcal R=-1\) exactly. A positive or negative hopping mismatch displaces this value by \(+0.0481\) or \(-0.0514\), respectively. Both shifts can be probed by measuring the complex second-harmonic conductivities in the two geometries of Eq.~(\ref{ff72}) and comparing the real part of their ratio with this prediction.

\section{Conclusion}
In this work, we have derived the orbital contribution to nonreciprocal
magnetotransport in a two-band crystalline system for two distinct field
configurations: a transverse electromagnetic mode that drives the
third-order response at $3\omega_0$, and an alternating electric field
combined with a static magnetic field that drives the current oscillating at $2\omega_0$. Starting from a finite wave vector
Matsubara Green's function, in which the wave vector dependence of the
interaction Hamiltonian and the current operators is retained, we resolved
the low-frequency response into contributions scaling as
$\tau^{3}$, $\tau^{2}$, $\tau^{1}$, and $\tau^{0}$.

The four contributions are distinguished by their quantum geometric content and
by the symmetry operations under which they are allowed. For the oscillating magnetic field configuration, upon symmetrization with respect to the current index and the three vector potential indices,
the $\tau^{3}$ contribution is an extrinsic nonlinear Ohmic response whose
interband part involves the quantum metric. The $\tau^{2}$ contribution is a
pure Hall response governed by the Berry curvature. The $\tau^{1}$
contribution is controlled by the energy-normalized quantum metric and
contains both Ohmic and Hall parts. The $\tau^{0}$ intrinsic contribution is
expressed through the Berry curvature and the skewness tensor, weighted by
the inverse square of the interband energy gap. The $\tau^{2}$ and
$\tau^{0}$ contributions are permitted in a time-reversal symmetric system but
require broken spatial inversion, whereas the $\tau^{3}$ and $\tau^{1}$
contributions require both symmetries to be broken. Such symmetry requirements also apply to the static field case.

For the static magnetic field configuration, we compared the Green's function
calculation with a semiclassical  treatment carried
through all four orders, with each term expressed in terms of a variety of quantum geometric quantities. Under the same collisionless adiabatic
switch-on prescription, the semiclassical result reproduces the Green's
function expression. Taking the conventional steady state dc limit at a
finite transport lifetime $\tau_{tr}$, by contrast, changes the relative weights of the
geometric terms in the response, even in its intrinsic contribution. We find that the $\tau^3_{tr}$ and  $\tau^2_{tr}$ terms reproduce the previously reported results, whereas the 
 $\tau^1_{tr}$ term yields the unrecognized normalized quantum metric and magnetic field induced shift contributions. When occupations relax toward the field-corrected Fermi distribution,
 the $\tau^0_{tr}$ term, not reported previously, is  purely Hall.
%We show that, for the tilted Dirac model, the peak amplitudes of both the longitudinal and the transverse intrinsic conductivities are larger in the collisionless adiabatic limit than in the steady state relaxation time approximation. As the in-plane electric field is rotated,  the predicted zero value  is a property of the intrinsic contribution in the steady dc limit, whereas in the collisionless limit it disappears, and the current keeps its sign throughout the rotation. 
In addition, we show that the skewness tensor contribution to the intrinsic conductivity is measurable in a two-dimensional array of chains under a static magnetic field normal to the plane.

The present Green's function calculation treats interband coherence and the
coupling to the orbital magnetic field explicitly and serves as a benchmark
for the clean, collisionless response. 
The distinction between the clean and steady dc responses can be seen from the
ratio $R_2/R_1$, which equals $1/2$ under collisionless switching and approaches
unity when the dc limit is taken at fixed transport lifetime.
These different weights survive even in the intrinsic conductivity.
For a strictly two dimensional system with
minimal orbital coupling, only the out of plane magnetic field
contributes, an in-plane field can enter through spin Zeeman coupling.
%Extending the analysis to dirty transport requires a scattering model that
%treats the self energy and the vertex corrections consistently, which we
%leave to future work.

\section*{Acknowledgements}
A. Z. acknowledges the support from Shanghai Magnolia Talent Plan Youth Project and Shanghai Normal University for initial start-up funding (Grant No. 307-AF0102-26-005306). 

%\section*{Competing interests}
%The authors declare no competing interests.

\section*{Data availability}
The data supporting this study’s findings are available
within the article.

\appendix
\renewcommand{\theequation}{S\arabic{equation}}
\setcounter{equation}{0}

\section*{Appendix A: Derivation of mixed electric--magnetic contribution to the effective Berry connection}
We seek the contribution to the Berry connection of the wave packet that is linear in both the electric field and a static orbital magnetic field.  We write  this contribution as
\begin{equation}
 A^{EB}_{a\mu}
 =e^2e^{st}E_\nu B_\rho D^a_{\mu\nu\rho}.
 \label{eq:EB-eff-start}
\end{equation}
We evaluate $D^a_{\mu\nu\rho}$
for two nondegenerate bands $a$ and $b$, to leading order in
$|s|/|\Delta_a|$, with $\Delta_a=\varepsilon_a-\varepsilon_b$.

At zero magnetic field, the perturbation $eE_\nu e^{st}\hat r_\nu$ mixes band $b$ into band $a$
with amplitude $eE_\nu e^{st}c^E_\nu$, where $c^E_\nu=r_\nu/\Delta_a$ and
$r_\nu=i\langle u_b|\partial_\nu u_a\rangle$.
The Berry connection thereby shifts by $2eE_\nu e^{st}\operatorname{Re}(r_\mu^*c^E_\nu)$.

In the presence of the magnetic field, it is convenient to work with the Weyl product. To first order in a uniform magnetic field, the magnetic Weyl product of two matrix-valued functions \(U(\mathbf{k})\) and \(V(\mathbf{k})\) of the kinetic momentum reads
\begin{equation}
U\star V
=
UV-\frac{i}{2}eB_\rho\epsilon_{\alpha\beta\rho}
(\partial_\alpha U)(\partial_\beta V)
+O(B^2).
\end{equation}
Let \(\Pi(E,B)\) denote the band projector in the presence of both the
electric and magnetic fields. At fixed magnetic field \(B\), we apply
an electric field along a single direction \(\nu\) and write
$\Pi(E,B)=P_B+eE_\nu e^{st} S_\nu+O(E_\nu^2)$.
 Here \(P_B\) is the band projector
in the presence of the magnetic field alone, 
$S_\nu$ is its linear response to the electric field.
The projector is idempotent,
\(\Pi\star\Pi=\Pi\), with \(\star\) denoteing the magnetic Weyl product, and  obeys the operator equation
\(i\partial_t\hat{\Pi}=[\hat H_{\mathrm{tot}},\hat{\Pi}]\), with
\(H_{\mathrm{tot}}=H+eE_\nu e^{st}\hat r_\nu\). 
Expanding these two conditions to first order in \(E_\nu\) and retaining \(s^0\), we have
\begin{equation}\label{s3}
P_B\star P_B=P_B,\qquad
P_B\star S_\nu+S_\nu\star P_B=S_\nu,
\end{equation}
\begin{equation}\label{s4}
[H,P_B]_\star=0,
\qquad
[H,S_\nu]_\star=-i\partial_\nu P_B.
\end{equation}
%In evaluating the mixed displacement, we retain only the  leading  \(s^0\) term of the gapped interband response. The transport factors \(sR_1\) and \(sR_2\) in Eq.~(\ref{f14}) are likewise retained until the dc limit is specified.

We expand the magnetic projector and its electric response to first order in $\mathbf B$ as
$P_B=P+eB_\rho R_\rho$ and
$S_{\nu}=S_\nu^{(0)}+eB_\rho S_{\nu\rho}^{(1)}$, with $\big(S_\nu^{(0)}\big)_{ba}=c^E_\nu$. Substituting these expansions into Eq.~(\ref{s4}) yields
\begin{align}\label{s5}
 [H,R_\rho]&=\tfrac i2\epsilon_{pq\rho}
        \{\partial_pH,\partial_qP\},\nonumber\\
 [H,S_{\nu\rho}^{(1)}]
 &=-i\partial_\nu R_\rho
   +\tfrac i2\epsilon_{pq\rho}\{\partial_pH,\partial_q S_\nu^{(0)}\}.
\end{align}
For any
matrix $O$ in the two-band basis,
\begin{align}\label{s6}
 (\partial_jO)_{ba}&=\mathcal D_j O_{ba}
  +\langle u_b|\partial_j u_a\rangle(O_{aa}-O_{bb}),
\end{align}
with $\mathcal D_j=\partial_j+\langle u_b|\partial_j u_b\rangle
                      -\langle u_a|\partial_j u_a\rangle$.
The zeroth-order part of Eq.~(\ref{s3}), $PS_\nu^{(0)}+S_\nu^{(0)}P=S_\nu^{(0)}$,  requires the diagonal entries of $S_\nu^{(0)}$ to vanish. Expanding $P_B\star P_B=P_B$ to first order in the magnetic field gives   
\begin{equation}
 \{P,R_\rho\}-R_\rho
   =\tfrac i2\epsilon_{pq\rho}(\partial_pP)(\partial_qP),
 \label{eq:ebwp-idempotent}
\end{equation}
whose right-hand side is traceless, while the trace of the left-hand side equals $(R_\rho)_{aa}-(R_\rho)_{bb}$. The two diagonal entries of $R_\rho$ are therefore equal.
For a traceless two-band matrix $T$,
$\{\partial_pH,T\}_{ba}=v_{\Sigma p}T_{ba}$.  Since both $\partial_qP$ and
$\partial_q S_\nu^{(0)}$ are traceless, the $ba$ element of Eq.~(\ref{s5}) thus gives
\begin{align}\label{s8}
 c_\rho^B&=\epsilon_{pq\rho}(\partial_q d_0)c_p^E,\nonumber\\
 c^{EB}_{\nu\rho}
 &=\frac{i}{\Delta_a}\big[
        \mathcal D_\nu c_\rho^B+
        \epsilon_{pq\rho}(\partial_q d_0)\mathcal D_p c_\nu^E\big],
\end{align}
where 
$c_\rho^B=(R_\rho)_{ba}$ and $c^{EB}_{\nu\rho}=\big(S_{\nu\rho}^{(1)}\big)_{ba}$.
The two terms describe, respectively, the electric perturbation of the magnetically prepared band and the magnetic perturbation of the electric admixture.

In the magnetic band, the position response is obtained by projecting
$C_{i\nu}=i[S_{\nu},\partial_iP_B]_\star$ onto $P_B$. To see this,
note that $ K_\nu=[ S_{\nu}, P_B]_\star$ generates the first-order
rotation of the band:  Eq.~(\ref{s3}) gives  $ P_B\star S_{\nu}\star P_B=0$, and hence
$[ K_\nu, P_B]_\star=S_{\nu}$, so that $\hat U \hat P_B \hat U^\dagger=\hat P_B+eE_\nu e^{st}\hat S_\nu+O(E^2)$ with $\hat U=e^{eE_\nu e^{st} \hat K_\nu}$. The resulting change of the position expectation, to first order in \(E_\nu\), is the expectation of 
$\partial_{eE_\nu e^{st}}(\hat U^\dagger\hat r_i \hat U)= [\hat r_i,\hat K_\nu]=i\widehat{\partial_i K_\nu}$.
The term $[\partial_i S_{\nu},P_B]_\star$
vanishes between two band projectors, leaving the band projection of $C_{i\nu}$.
We write $C_{i\nu}=C_{i\nu}^{(0)}+eB_\rho C^{(1)}_{i\nu\rho}$ and define
$D^a_{i\nu\rho}=\big(C^{(1)}_{i\nu\rho}\big)_{aa}$. This yields
\begin{align}\label{s9}
 D^a_{i\nu\rho}=2\operatorname{Re}\big[
 r_i^*c^{EB}_{\nu\rho}
 +(i\mathcal D_i c_\rho^B)^*c_\nu^E\big]+\frac{1}{2}\epsilon_{pq\rho}
\{\partial_pS_\nu^{(0)},\partial_q\partial_iP\}_{aa}.
\end{align}
Since $(\partial_iP)_{aa}=(\partial_iP)_{bb}=0$,
Eq.~\eqref{s6} implies
$(\partial_q\partial_iP)_{ba}=-i\mathcal D_q r_i$ and
$\mathcal D_qr_i=\mathcal D_i r_q$. This gives
\begin{align}
 \frac{1}{2}\epsilon_{pq\rho}
\{\partial_pS_\nu^{(0)},\partial_q\partial_iP\}_{aa}
 =-\epsilon_{pq\rho}\partial_q
              \left(\frac{I^a_{\nu;ip}}{\Delta_a}\right),
\end{align}
where $I^a_{i;\nu p}\equiv\operatorname{Im}c^a_{i;\nu p}
 =\operatorname{Im}(r_i^*\mathcal D_p r_\nu)$
is  the imaginary part of the geometric connection. 

Taking the
half-sum under $\mu\leftrightarrow\nu$ at fixed $\rho$, and substituting
Eq.~\eqref{s8} into Eq.~\eqref{s9}
with $F^a_{\mu\nu}=-2\operatorname{Im}(r_\mu^*r_\nu)$, we obtain
\begin{align}\label{ss11}
 D^a_{(\mu\nu)\rho}=\mathcal K^a_{\mu\nu\rho}
 =\epsilon_{pq\rho}\operatorname{Sym}_{\mu\nu}
 \left[-\partial_q\left(\frac{I^a_{\mu;\nu p}}{\Delta_a}\right)
 -\frac{3v_{\Sigma q}}{\Delta_a^2}I^a_{\mu;\nu p}
 +\frac{F^a_{\nu p}}{\Delta_a}
 \partial_\mu\left(\frac{v_{\Sigma q}}{\Delta_a}\right)\right].
\end{align}
For the half-difference, the terms containing
$\mathcal D_\nu c^B_\rho$ and $\mathcal D_\mu c^B_\rho$ cancel.
Differentiating $F^a_{\mu\nu}$ gives
$I^a_{\mu;\nu p}-I^a_{\nu;\mu p}=-\partial_pF^a_{\mu\nu}/2$,
so that
\begin{align}
 D^a_{[\mu\nu]\rho}
 &=\frac{1}{4}\epsilon_{pq\rho}\left[
 -\partial_q\left(\frac{\partial_pF^a_{\mu\nu}}{\Delta_a}\right)
 +v_{\Sigma q}\partial_p\bar F^a_{\mu\nu}\right]\nonumber\\
 &=\frac{1}{4}\epsilon_{pq\rho}
 (v_{\Sigma q}+\partial_q\Delta_a)\partial_p\bar F^a_{\mu\nu}
 =\frac{1}{2}\mathcal L_\rho\bar F^a_{\mu\nu}.
 \label{eq:EB-eff-antisymmetric}
\end{align}
Adding the half-sum and the half-difference gives the coefficient of the effective connection,
\begin{equation}\label{s13}
 D^a_{\mu\nu\rho}=\mathcal K^a_{\mu\nu\rho}
       +\tfrac12\mathcal L_\rho\bar F^a_{\mu\nu}.
\end{equation}

\section*{Appendix B: Derivation of wave packet energy correction $\tilde\varepsilon^{(3)}_a$}
We next derive the quasistatic correction to the wave packet energy that is quadratic in the electric field and linear in the magnetic field. Two contributions enter at this order. The first is the change in the internal energy of a wave packet prepared in the magnetic field, and the second arises when this energy is expressed in terms of the final kinetic momentum.

We first consider the internal energy at fixed reference momentum. For the electric perturbation \(V=e\mathbf E\cdot\hat{\mathbf r}\), the admixture of band \(b\) into band \(a\) is \(c_b=V_{ba}/(\varepsilon_a-\varepsilon_b)\). To second order in the electric field, this admixture changes the internal energy and the mean position according to
\begin{eqnarray}\label{Ss}
\delta\varepsilon_{\mathrm{int}}
=(\varepsilon_b-\varepsilon_a)|c_b|^2,
\qquad
e\mathbf E\cdot\delta\mathbf r
=2\operatorname{Re}(V_{ab}c_b)
=2(\varepsilon_a-\varepsilon_b)|c_b|^2.
\end{eqnarray}
Thus \(\delta\varepsilon_{\mathrm{int}}=-e\mathbf E\cdot\delta\mathbf r/2\). Applying the same perturbation to the magnetically prepared band and retaining the term linear in \(\mathbf B\) gives
\begin{eqnarray}
\delta\varepsilon_{a,\mathrm{ref}}^{(3)}
=-\frac{e}{2} E_ie^{st} A_{ai}^{EB,\mathrm{pos}},
\end{eqnarray}
where \(A_{ai}^{EB,\mathrm{pos}}\) is the shift of the center of the normalized reference wave packet.

To evaluate the above expression, we relate this displacement to the effective connection \(A_{ai}^{EB}\) obtained in Eq.~(\ref{s13}). In the local two-band projection used above, the numerator of the position expectation value is \(A^E_{ai}+A^{EB}_{ai}\), while the normalization factor is \(\mathrm trP_B=1+eB_\rho\Omega_{a\rho}\). Expanding their ratio to first order in \(\mathbf B\) gives
\begin{eqnarray}\label{S15}
A^E_{ai}+A^{EB,\mathrm{pos}}_{ai}
&=&\frac{A^E_{ai}+A^{EB}_{ai}}
{1+eB_\rho\Omega_{a\rho}}+O(EB^2),\nonumber\\
A^{EB,\mathrm{pos}}_{ai}
&=&e^2E_\gamma B_\rho e^{st}
\left(
\mathcal K^a_{i\gamma\rho}
+\frac{1}{2}\mathcal L_\rho\bar F^a_{i\gamma}
-\Omega_{a\rho}\mathcal G^a_{i\gamma}
\right),
\end{eqnarray}
where we used \(A^E_{ai}=eE_\gamma e^{st}\mathcal G^a_{i\gamma}\). Since \(\bar F^a_{i\gamma}\) is antisymmetric in \(i\) and \(\gamma\), its contraction with the symmetric product \(E_iE_\gamma\) vanishes. Equation (\ref{S15}) then reduces to
\begin{eqnarray}\label{S17}
\delta\varepsilon_{a,\mathrm{ref}}^{(3)}
=-\frac{e^3}{2}E_\nu E_\gamma B_\rho e^{2st}
\left(
\mathcal K^a_{\nu\gamma\rho}
-\Omega_{a\rho}\mathcal G^a_{\nu\gamma}
\right).
\end{eqnarray}

It remains to express the dispersion in terms of the final kinetic momentum \(\mathbf k\). For a fixed applied electric impulse, the Lorentz equation gives \(d(\delta\mathbf k)=e\mathbf B\times d(\delta\mathbf r)\). The second-order electric displacement therefore produces the momentum shift \(\delta\mathbf k^{EEB}=e\mathbf B\times\mathbf A_a^{EE}\). Since the reference momentum is \(\mathbf k-\delta\mathbf k^{EEB}\),  the corresponding change in the dispersion is
\begin{eqnarray}\label{s20}
-\mathbf v_a\cdot\delta\mathbf k^{EEB}
=e\mathbf B\cdot(\mathbf v_a\times\mathbf A_a^{EE}).
\end{eqnarray}
Adding Eqs.~(\ref{S17}) and~(\ref{s20}) and inserting the expression for \(\mathbf A_a^{EE}\), we obtain
\begin{eqnarray}\label{s181}
\tilde\varepsilon_a^{(3)}
=e^3E_\nu E_\gamma B_\rho e^{2st}
\Bigg[
\epsilon_{ij\rho}v_{ai}
\left(
-3\bar T^a_{j\nu\gamma}
+\frac12\operatorname{Sym}_{\nu\gamma}
             \partial_\nu\bar F^a_{j\gamma}
\right)
-\frac12\mathcal K^a_{\nu\gamma\rho}
+\frac12\Omega_{a\rho}\mathcal G^a_{\nu\gamma}
\Bigg].
\end{eqnarray}
All quantities in Eq.~(\ref{s181}) are evaluated at the same kinetic momentum as the effective connection in Eq.~(\ref{s13}).

\section*{Appendix C: Expressions of quantum geometric quantities in a general two-by-two Hamiltonian}
In this appendix, we present the explicit expressions of the quantum geometric quantities in this paper to facilitate  calculations. Consider a general $2\times2$ Hamiltonian
\begin{eqnarray}\label{ff1}
H=d_0\sigma_0+\mathbf d\cdot\boldsymbol\sigma,
\end{eqnarray}
whose eigenenergies are $\varepsilon_a=d_0+a d$, with $d=|\mathbf d|$ and $a=\pm$.
Starting from this Hamiltonian, the quantum geometric quantities that appear in this paper can be expressed in terms of the unit vector $\hat{\mathbf d}=\mathbf d/d$ as follows:
\begin{eqnarray}\label{ff2}
F^a_{\mu\nu}&=&-\frac {a}{2} \hat{\mathbf d}\cdot\big(\partial_\mu\hat{\mathbf d}\times\partial_\nu\hat{\mathbf d}\big),\\
\bar F^a_{\mu\nu}&=&-\frac {a}{8d^2} \hat{\mathbf d}\cdot\big(\partial_\mu\hat{\mathbf d}\times\partial_\nu\hat{\mathbf d}\big),\\
g_{\mu\nu}&=&\frac{1}{4} \partial_\mu\hat{\mathbf d}\cdot \partial_\nu\hat{\mathbf d},\\
 \mathcal{G}^a_{\mu\nu}&=&\frac{a}{4d} \partial_\mu\hat{\mathbf d}\cdot \partial_\nu\hat{\mathbf d},\\
\Omega_{a\rho}&=&-\frac{a}{4}\epsilon_{\rho\mu\nu}\hat{\mathbf d}\cdot\big(\partial_\mu\hat{\mathbf d}\times\partial_\nu\hat{\mathbf d}\big),\\
 M_{a\rho}&=&-\frac{d}{4}\epsilon_{\rho\mu\nu}\hat{\mathbf d}\cdot\big(\partial_\mu\hat{\mathbf d}\times\partial_\nu\hat{\mathbf d}\big),\\
 W_a&=&-\frac{a}{4}\big(\partial_{\rho}d_0+a\partial_{\rho}d\big)\epsilon_{\rho\mu\nu}\hat{\mathbf d}\cdot\big(\partial_\mu\hat{\mathbf d}\times\partial_\nu\hat{\mathbf d}\big),\\
 \Lambda^a_{
\mu\rho}&=&\epsilon_{\rho\eta\delta}\Big[\frac{a\partial_\delta d_0}{4d}\partial_\mu\hat{\mathbf d}\cdot \partial_\eta\hat{\mathbf d}+\frac{1}{8}\partial_\delta\big(\partial_\mu\hat{\mathbf d}\cdot \partial_\eta\hat{\mathbf d}\big)\Big],\\
c^a_{\mu;\nu\gamma}&=&\frac{1}{4}\partial_\mu\hat{\mathbf d}\cdot \partial_\nu\partial_\gamma\hat{\mathbf d}+\frac{ia}{4}\hat{\mathbf d}\cdot\big(\partial_\mu\hat{\mathbf d}\times \partial_\nu\partial_\gamma\hat{\mathbf d}\big),\\
T^a_{\mu\nu\gamma}&=&\frac{a}{12}\hat{\mathbf d}\cdot\big(\partial_\mu\hat{\mathbf d}\times\partial_\nu\partial_\gamma\hat{\mathbf d}+\partial_\nu\hat{\mathbf d}\times\partial_\gamma\partial_\mu\hat{\mathbf d}+\partial_\gamma\hat{\mathbf d}\times\partial_\mu\partial_\nu\hat{\mathbf d}\big),
\end{eqnarray}
\begin{eqnarray}\label{fin}
\bar T^a_{\mu\nu\gamma}&=&\frac{a}{48d^2}\hat{\mathbf d}\cdot\big(\partial_\mu\hat{\mathbf d}\times\partial_\nu\partial_\gamma\hat{\mathbf d}+\partial_\nu\hat{\mathbf d}\times\partial_\gamma\partial_\mu\hat{\mathbf d}+\partial_\gamma\hat{\mathbf d}\times\partial_\mu\partial_\nu\hat{\mathbf d}\big),
\end{eqnarray}
\begin{eqnarray}
\mathcal K^a_{\nu\gamma\rho}&=&
-\epsilon_{\rho \xi \lambda}\operatorname{Sym}_{\nu\gamma}
\Bigg[\left(\partial_\lambda+\frac{3a\partial_\lambda d_0}{d}\right)
\left(\frac{\hat{\mathbf d}\cdot\big(\partial_\nu\hat{\mathbf d}\times\partial_\gamma\partial_\xi\hat{\mathbf d}\big)}{8d}\right)\nonumber\\&&
+\frac{a\hat{\mathbf d}\cdot\big(\partial_\gamma\hat{\mathbf d}\times\partial_\xi\hat{\mathbf d}\big)}{4d}
\partial_{\nu}\left(\frac{\partial_\lambda d_0}{d}\right)\Bigg].
\end{eqnarray}

\bibliographystyle{unsrt}
\bibliography{ref}

\end{document}